# Multimodal Autonomous Exploration of the Time-Temperature Parameter Space for Thin-Film Solid-State Metal Dealloying

Cheng-Chu Chung[1*], Ruipeng Li[2], Siyu Wu[2], Honghu Zhang[2], Phillip M. Maffettone[2], Marcus M. Noack[3], Carly Zincone[1], Kim Kisslinger[4], Sheng Zhang[5], Fernando Camino[4], Ming Lu[4], Nikhil Tiwale[4], Bruce Ravel[6], Kevin G. Yager[4], Yu-chen Karen Chen-Wiegart[1, 2]

1 Department of Materials Science and Chemical Engineering, Stony Brook University, Stony Brook, NY 11794, USA
2 National Synchrotron Light Source II, Brookhaven National Laboratory, Upton, NY 11973, USA
3 Applied Mathematics and Computational Research Division, Lawrence Berkeley National Laboratory, Berkeley, CA, 94720, USA
4 Center for Functional Nanomaterials, Brookhaven National Laboratory, Upton, NY 11973, USA
5 Advanced Science Research Center, The Graduate Center of the City University of New York, New York, NY 10031, USA
6 Material Measurement Laboratory, National Institute of Standards and Technology, Gaithersburg, MD 20899, USA

*Corresponding Author: Karen.Chen-Wiegart@stonybrook.edu
ORCID: Bruce Ravel, 0000-0002-4126-872X

## Abstract

Thin-film solid-state metal dealloying (SSMD) produces nanostructures through selective diffusion, but the processing conditions that govern their formation remain difficult to identify experimentally. Here, a multimodal workflow was developed in which autonomous experiments with in-situ grazing-incidence small- and wide-angle X-ray scattering explored a time-temperature space, and the selected conditions triggered X-ray absorption near-edge structure spectroscopy and electron microscopy. In Sc/V-Mn/Sc, oxidation-driven phase separation formed V-rich nanoscale domains without Mn-Sc interdiffusion. In Cr/Cu-Ni/Cr, dealloying proceeded mainly through Ni diffusion into the Cr layers, forming an interconnected Ni(Cr) nanostructure. Autonomous mapping of Cr/Cu-Ni/Cr identified a morphological transition above 700 °C and further growth after 2000 seconds. Autonomous decision-making jointly driven by three X-ray signals across two synchrotron beamlines was also demonstrated. This approach enables efficient exploration of irreversible materials transformations and provides informative data for machine-learning-guided materials design.

# 1. Introduction

Dealloying is a self-organizing process in which a selected component is removed from a parent alloy or dissolved into a dealloying solvent, creating bicontinuous porous or composite nanostructures.[1-3] In solid-state metal dealloying (SSMD), this selective dissolution occurs through solid-state interdiffusion between the parent alloy and a solid solvent metal, enabling the formation of nanostructures without a liquid phase.[3-5] The resulting morphology and phase evolution depend on coupled thermodynamic and kinetic factors, including the relative stability of the constituent phases, the thermodynamic driving force for selective dissolution or phase formation, as well as the dissolution rate and atomic diffusivities. Consequently, processing conditions such as composition, temperature, and treatment time play critical roles in determining the dealloying pathway and the resulting phase and nanostructure evolution. Identifying the processing conditions that initiate dealloying and lead to a target nanostructure has relied largely on empirical trial and error to date.[6] This approach becomes inefficient when broad combinations of material selections and processing parameters must be explored to identify their effects on the resulting morphology and composition.

Machine-learning (ML) methods are increasingly being applied in materials discovery to identify relationships among composition, structure, processing conditions, and material properties, thereby facilitating property prediction and materials design.[7-9] However, available experimental datasets are often too limited to establish reliable correlations across the broad compositional and processing space relevant to dealloying. Models trained on sparse datasets may therefore have limited predictive capability when applied to unexplored material combinations or processing conditions. The vast design space of elements, compositions, structures, and processing conditions further limits model development. Autonomous experimentation (AE),[10-13] in which experiments are iteratively selected, conducted, analyzed, and used to update a decision model toward a defined scientific objective, can address this limitation by coupling ML-guided decision-making with real-time measurements. Experimental conditions can be selected iteratively across a wide processing-parameter space, allowing the model to explore previously unmeasured regions and prioritize conditions that provide the most informative measurements. The newly acquired data can then be used to improve the existing model and guide subsequent exploration. This iterative workflow reduces dependence on exhaustive sampling and concentrates experimental resources on regions of greatest scientific interest.

For SSMD, this adaptive exploration provides a means to efficiently navigate the multidimensional processing space and identify the conditions associated with the onset and evolution of dealloying. AE has emerged as a promising approach for materials synthesis, processing optimization, and characterization,[14-17] including the autonomous mapping of processing phase diagrams by laser annealing.[18] For materials processing such as SSMD, in-situ characterization is particularly valuable because the effects of temperature and time are coupled, and the material evolves continuously during heating. The onset of dealloying can occur within a narrow time-temperature window, which may be difficult to identify through ex-situ characterization alone. Resolving these transitions through AE requires consideration of the temporal constraints when selecting measurement conditions in real time, as the experiment progresses. In addition, dealloying involves coupled nanoscale morphological, crystalline structural, and chemical evolution, requiring multimodal characterization that combines complementary measurement techniques to determine how these changes develop across the processing space. Integrating AE with multimodal characterization therefore provides a framework for efficiently resolving the processing-structure relationships and critical transitions that govern SSMD.

In this study, temperature-gradient screening[19] was integrated with autonomous in-situ grazing-incidence small- and wide-angle X-ray scattering (GISAXS/GIWAXS) exploration across a time-temperature parameter space, tracking the evolution of nanoscale morphology and crystalline phase, respectively. X-ray absorption near-edge structure (XANES) spectra were collected on separately treated sample twins at the conditions selected in situ to follow the chemical state, establishing a route toward autonomous experiments driven by multiple signals. Local scanning transmission electron microscopy (STEM) was subsequently performed at the critical transition identified by the autonomous exploration, providing high-fidelity confirmation of the elemental distribution. A proof-of-concept cross-beamline autonomous experiment was further demonstrated, in which three complementary signals, GISAXS and GIWAXS from one beamline and XANES from another, were integrated into a multi-task Gaussian-process model to jointly guide real-time experimental decision-making.

The Sc/V-Mn/Sc and Cr/Cu-Ni/Cr thin films were selected as model systems in which the dissolved element is hypothesized to form an intermetallic in one case and a solid solution in the other. This approach efficiently explores the high-dimensional processing space of dealloying, provides mechanistic insight, and directs measurements toward the most informative conditions, supplying the experimental data needed to train and refine machine-learning models for designing dealloyed nanostructures. This approach also provides a strategy for autonomous exploration of continuously evolving materials, with potential applications to materials under processing and operating conditions involving coupled phase transformations, morphological evolution, and chemical reactions. This work also sets the stage for future real-time multimodal autonomous experiments in which measurements and decision-making can be coordinated across multiple synchrotron beamlines or even facilities.

## 2. Methods and characterization

The overall experimental scheme involved two sets of samples, each used for complementary characterization at two different beamlines. At the Complex Materials Scattering beamline (CMS, 11-BM) of National Synchrotron Light Source II (NSLS-II), Brookhaven National Laboratory (BNL), as-deposited stripe films were heated in situ to generate a continuous temperature gradient along the film. The dealloying process was monitored in real time using autonomous GISAXS/GIWAXS measurements. At the Beamline for Materials Measurement (BMM, 6-BM) of NSLS-II, BNL, sample twins of the stripe films, prepared and gradient-treated by the same method, were dealloyed ex situ for a set of fixed durations, and XANES was subsequently measured on these treated films at positions identified by the autonomous experiment. Position along the stripe therefore corresponds to temperature in both cases, whereas time is resolved continuously during the in-situ measurement at CMS and sampled discretely across the sample twins at BMM. The details are described below.

## 2.1 Thin-film preparation and laser-based thermal gradient processing

A C-plane sapphire wafer ((0001), 0.5 mm thick) was cut into a 40 mm × 10 mm rectangle and adhered to a 45 mm × 10 mm bare silicon (Si) substrate using high-temperature carbon paste (PELCO[1], Ted Pella, Inc.). The carbon paste was allowed to cure at room temperature for 2 h, followed by stepwise thermal curing for 2 h at 93 °C and 2 h at 260 °C to achieve the final mechanical properties. The bonded substrate was then loaded into a physical vapor deposition system (Kurt J. Lesker PVD75) at the Center for Functional Nanomaterials (CFN), BNL, for thin-film sputter deposition. The sputtering chamber was first pumped down to a base pressure of $6.7 \times 10^{-4}$ Pa ($5 \times 10^{-6}$ torr) and then backfilled with Ar to 0.80 Pa ($6 \times 10^{-3}$ torr). Using direct-current (DC) magnetron co-sputtering, $Ar^+$ ions sequentially bombarded high-purity 3-inch-diameter sputtering targets (Kurt J. Lesker Company) consisting of the solvent metal C (Sc or Cr, 99.9 %), the parent alloy A-B (V-Mn or Cu-Ni, 40/60 atomic fraction, 99.95 %), and the solvent metal C again, respectively, forming a C/A-B/C sandwich configuration. The A-B layer thickness was fixed at 400 nm, while the C-layer thickness was selected for each system. Each Sc layer was 225 nm thick, resulting in an overall Mn to Sc atomic ratio of 2 to 1, rather than 1 to 1, to limit X-ray attenuation by the top Sc layer. Each Cr layer was 255 nm thick, resulting in an overall 1 to 1 atomic ratio of Ni to Cr.

[1] Certain equipment, instruments, software, or materials are identified in this paper in order to specify the experimental procedure adequately. Such identification is not intended to imply recommendation or endorsement of any product or service by NIST, nor is it intended to imply that the materials or equipment identified are necessarily the best available for the purpose.

The as-deposited thin films were heated using a laser-based photothermal annealer (PTA) equipped with a 980 nm infrared laser,[19-22] operated in two modes: 1) in-situ at CMS during the autonomous experiment, and 2) ex-situ in a laboratory at NSLS-II adjacent to CMS to prepare the sample twins subsequently measured at BMM.

First, for the in-situ experiments at CMS, the PTA was configured to establish a continuous temperature gradient along the thin-film stripe. The additional 5 mm head region of the Si substrate beneath the sapphire was heated by the PTA laser, with the laser line spot positioned 1 mm away from the sapphire edge. The cold end was clamped in contact with a base heater maintained at 100 °C, allowing a temperature gradient to form along the 40 mm stripe substrate. The temperature profile was calibrated using salts with different melting points,[19] spanning approximately 100 °C to 817 °C. During heating, the sample environment was enclosed with an aluminum-steel lid containing quartz and Kapton windows for laser and X-ray transmission. Before heating, the chamber was filled with forming gas (2.92 % $H_2$, balance Ar; 99.999 %, Airgas), which was continuously flowed to minimize oxidation of the thin films. During the in-situ experiments at CMS, the thin-film samples were heated continuously while GISAXS/GIWAXS measurements were performed at autonomously selected positions along the temperature gradient.

For the ex-situ treatments, the same annealer geometry, gradient calibration, and gas environment were used, but each film was heated for a fixed duration and then removed from the PTA setup for measurement at BMM. Six sample twin films were heated for 300 seconds, 600 seconds, 1200 seconds, 1800 seconds, 3600 seconds, and 5400 seconds, respectively.

## 2.2 High-throughput phase and morphological characterization via grazing-incidence small-/wide-angle X-ray scattering

The thin-film stripe samples were characterized by GISAXS/GIWAXS at the CMS beamline, NSLS-II, BNL, using an incident angle of 0.2°. This grazing-incidence geometry enhances surface sensitivity, enabling nanoscale structural and morphological features within the thin films to be detected. GISAXS/GIWAXS measurements were collected during three experimental stages: 1) from the pristine films before heating, 2) at autonomously selected conditions during in-situ heating, and 3) along the temperature gradient after completion of the autonomous experiments (end-state scans). During the in-situ, autonomous experiment, the time-temperature coordinates selected at CMS were communicated to BMM in real time to guide the corresponding XANES measurements.

For the in-situ experiment, the PTA system was positioned along the X-ray beam path, and the beam energy was tuned to 17.0 keV, corresponding to a wavelength of ≈ 0.7294 Å. The sample height and travel range were aligned with the beam to ensure that autonomous, data-driven scanning could access the defined spatial parameter space of 0 mm to 30 mm, corresponding to the calibrated temperature range. Scattering patterns were collected using DECTRIS PILATUS 800K and 2M detectors with a pixel size of 172 μm. The sample-to-detector distances were set to 0.225 m and 6 m for GIWAXS and GISAXS, respectively. One-dimensional GIWAXS profiles were obtained by azimuthally averaging the two-dimensional scattering patterns over a wide-angle range of 0.8 $Å^{-1}$ to 4.5 $Å^{-1}$, whereas one-dimensional GISAXS profiles were extracted by integrating a rectangular line cut along $q_{xy}$ over 0.004 $Å^{-1}$ to 0.1 $Å^{-1}$. The sample-to-detector distances were calibrated using cerium oxide and silver behenate (AgBH) powder standards for GIWAXS and GISAXS, respectively, selected according to the relevant scattering-vector ranges.

## 2.3 Chemical states and local bonding environment analysis through X-ray absorption near-edge structure spectroscopy

The chemical state and local bonding environment of the thin-film materials were analyzed using XANES spectroscopy at the BMM beamline, NSLS-II, BNL. Six sample twins, treated for different durations (300 seconds, 600 seconds, 1200 seconds, 1800 seconds, 3600 seconds, and 5400 seconds), as described for the ex-situ sample preparation, were mounted laterally at separate positions on a single vertical wheel holder, with the thermal-gradient direction of each stripe oriented perpendicular to the X-ray beam path. Vertical translation of the sample stage therefore brought any point along the stripe into the beam, with each corresponding to a different heating temperature. The six treatment durations provided the discrete time points of the ex-situ XANES exploration.

During the in-situ autonomous experiment at CMS, the selected time-temperature coordinates were communicated to BMM in real time to guide XANES measurements on the corresponding ex-situ treated sample twins. XANES was acquired on the sample twin whose pre-treatment duration closely matched the time selected by the CMS autonomous experiment, and the measurement position along the film was determined by the selected temperature. In the tri-signal experiment, every time-temperature coordinate selected at CMS was measured by XANES at BMM. The selected temperature determined the measurement position along the sample twin, while the selected time was rounded up to the nearest available pre-treatment duration. For instance, times up to 300 seconds were measured on the 300-second sample twin, times greater than 300 seconds to 600 seconds on the 600-second sample twin, and so on. Measurements were performed in a glancing angle geometry at an incident angle of 4.5° to enhance the fluorescence signal from the thin film relative to the substrate. XANES spectra were collected in fluorescence mode at the absorption edge corresponding to each system: the Mn K-edge for the Sc/V-Mn/Sc system (Run 1 and 2 in **Table 1**) and the Ni K-edge for the Cr/Cu-Ni/Cr system (Run 3). For the tri-signal experiment (Run 4), the Cr K-edge measured instead. Within each sample, the probed position along the stripe corresponded to the temperature at which the GISAXS/GIWAXS analysis indicated the formation of new phases. Prior to each sample scan, a reference spectrum from the corresponding metal foil was collected in transmission mode for energy calibration and subsequent data processing. To improve the signal-to-noise ratio, two to four scans were collected at each sample location and averaged for analysis.

In an additional proof-of-concept experiment, the XANES signal from BMM was also incorporated into the autonomous decision-making process, as described in Supporting Information **Section S3**.

## 2.4 Autonomous experiment control and decision-making

Autonomous exploration of the dealloying C/A-B/C metal thin-film system was performed using gpCAM[23], a Gaussian-process-based framework for autonomous data acquisition and decision-making under uncertainty, to guide experimental measurements in real time. Four autonomous experiment runs were conducted using three decision-making modes: single-signal, dual-signal, and tri-signal, to explore the time-temperature parameter space of the two thin-film systems. The experiments differed in the X-ray signals used for autonomous decision-making and whether measurements from one or two beamlines were incorporated into the decision model. **Table 1** summarizes the experimental configurations and corresponding results presented in this work.

**Table 1.** Summary of autonomous experimental configurations and corresponding results. In all experiments, GISAXS and GIWAXS measurements were collected simultaneously at CMS, while XANES measurements were coordinated in real time at BMM using corresponding ex-situ treated sample twins. All three X-ray signals were therefore acquired during the experiments, although only the signals indicated in the table were used to drive autonomous decision-making. In the tri-signal experiment, XANES data from BMM were additionally incorporated into the decision-making model as they became available.

| Run | Signal | Material system | Signals driving AE | Beamlines driving AE | Primary AE results |
| --- | --- | --- | --- | --- | --- |
| **1** | Single-signal | Sc/V-Mn/Sc | GISAXS $R_g$ | CMS | Figure 3b |
| **2** | | | GIWAXS peak position | CMS | Figure 4a–d |
| **3** | Dual-signal | Cr/Cu-Ni/Cr | GISAXS $R_g$<br>+ GIWAXS peak position | CMS | Figures 3c, d<br>and 4e–h |
| **4** | Tri-signal | | GISAXS $R_g$<br>+ GIWAXS peak position<br>+ Cr K-edge XANES<br>white-line energy | CMS + BMM | Figure 7 and<br>Figure S8 |

At each experimental condition, two-dimensional GISAXS and GIWAXS patterns were collected and reduced to one-dimensional intensity profiles $(I)$. For the real-time GIWAXS peak fitting, the profile was weighted to give the enhanced scattering intensity, defined as $q^2I$, where $q$ is the scattering-vector coordinate of the profile for the azimuthally integrated GIWAXS profile. The response variables for the Gaussian-process (GP) model were obtained by automated fitting in real time: the radius of gyration ($R_g$) from Guinier analysis of the unweighted GISAXS linecuts in SciAnalysis in the GISAXS-driven experiments, and the position of a selected peak in the $q^2I$-weighted GIWAXS profile in the GIWAXS-driven experiments.

For Sc/V-Mn/Sc, two separate autonomous experiments were performed, driven by GISAXS and GIWAXS, respectively, and the signal not used for decision-making was acquired at the same points. For Cr/Cu-Ni/Cr, both responses drove a dual-signal exploration, in which a multi-task GP modeled the two signals jointly (**Section S3**). A separate proof-of-concept tri-signal autonomous experiment was also performed on Cr/Cu-Ni/Cr, integrating GISAXS and GIWAXS signals from CMS with Cr K-edge XANES measurements from BMM. The three signals were jointly modeled using a multi-task GP, with XANES data incorporated asynchronously as they became available to guide subsequent measurement selection across the two beamlines (Supporting Information, **Section S3**). In all four experiments, CMS-selected measurement coordinates were communicated to BMM in real time to guide XANES acquisition on ex-situ treated sample twins; however, only in the tri-signal experiment were the XANES results incorporated into the GP model to guide subsequent autonomous measurements.

The exploration was conducted over a two-dimensional parameter space $(t, T)$ corresponding to dealloying time and temperature, respectively. The inputs to the GP were the measurement position $x$ along the thermal-gradient stripe and the elapsed heating time $t$, which advanced continuously during the exploration. Because the local temperature is set by the distance from the laser spot, $x$ was converted to temperature $T$ through the gradient calibration only in post-processing, for visualization of the resulting maps. In all two-dimensional maps, time is plotted along the horizontal axis and temperature along the vertical axis. The total experimental budget was 2 h.

Initial measurements were obtained by randomly selecting five points within the bounded domain $[t_{\min}, t_{\max}]$ and $[x_{\min}, x_{\max}]$ to initialize GP model. The response surface was modeled with a composite kernel based on a Matérn function,[24] with hyperparameters learned from the measurements; the full kernel definition is given in **Section S1**. Model hyperparameters were re-optimized by maximum likelihood during the experiment, using a global optimization routine executed asynchronously so that training did not block data acquisition. As more measurements were collected, the model adjusted the parameters that determine how smooth the predicted response is and how strongly measurements at different positions and times are related. After each new measurement, the GP updated both its posterior mean, which is the best prediction of the response across the $(t, x)$ parameter space, and its posterior covariance, which quantifies the uncertainty of those predictions throughout the $(t, x)$ parameter space. The acquisition function was defined as the posterior variance, that is, the model's own estimate of how uncertain its prediction is at each point of the parameter space, corresponding to an uncertainty-driven sampling strategy. At each iteration, the next measurement location was selected by maximizing the posterior variance with the global optimizer in gpCAM, thereby prioritizing poorly explored regions of the parameter space while reducing redundant sampling in well-constrained areas.

Hardware feasibility was enforced through a kinematic constraint based on the sample stage speed ($v = 3 \text{ mm/s}$), which limited the allowable displacement between successive measurements. The stage speed therefore bounds how far the position coordinate can move between consecutive points, so the positions reachable at each step depend on the time available for stage motion. This constraint defined a dynamically reachable region in $(t, x)$ space and ensured that all proposed measurement points were experimentally accessible within the allocated time. In total, approximately 70 measurements were acquired in each autonomous experiment.

## 2.5 Post-hoc X-ray data analysis

Because the real-time response was extracted by automated fitting within a fixed $q$ window, it was sensitive to peaks that shifted, disappeared, or were replaced during dealloying. The time-temperature maps reported in this work were therefore obtained by post-hoc reanalysis of the patterns recorded at the autonomously selected $(t, x)$ conditions: the relevant features were re-extracted, the GP model was retrained with measurement uncertainties scaled to reflect the observed experimental scatter, guided by leave-one-out cross-validation, and first-derivative maps were computed from the resulting posterior mean (**Section S2**). Because the acquisition function is the posterior variance, which depends mainly on where measurements were made rather than on the measured values, the autonomously selected conditions remain a valid sampling of the $(t, x)$ space for this reanalysis. For the dual- and tri-signal experiments on Cr/Cu-Ni/Cr, each signal was refit with its own single-task GP rather than the multi-task GP used during the experiment, and the XANES white-line index (a combined metric based on the white-line peak energy and normalized peak height, defined in Section 3.7) was mapped on the same time-temperature grid as the GISAXS and GIWAXS responses.

The analysis methods described below were applied to the pristine and end-state scans, as well as to the post-hoc reanalysis of the autonomously acquired data; the real-time analysis used for autonomous decision-making is described separately in **Section 2.4**.

For GISAXS, although Guinier analysis was used for real-time autonomous decision-making due to its simplicity, it was not used in the post-hoc reanalysis because Guinier analysis assumes dilute, monodisperse, non-interacting scatterers, whereas the dealloyed films form dense, interconnected nanostructures whose scattering is dominated by an interference peak. Instead, the one-dimensional GISAXS profiles, obtained as horizontal linecuts along the in-plane scattering vector $q_r = \sqrt{q_x^2 + q_y^2}$, were analyzed in the Kratky representation ($q^2 I$ versus $q$) using a model-free peak-finding procedure, in which the characteristic peak was taken as the most prominent local maximum; profiles without a sufficiently prominent maximum were classified as having no resolved peak. The peak position $q_0$ gives the characteristic length $d = 2\pi/q_0$, which reflects the average spacing between nanoscale features, and the full width at half maximum of the peak, $\Delta q$, measured relative to the prominence baseline, gives the correlation length $\xi = 2\pi/\Delta q$, which reflects the extent of local ordering. A narrower scattering peak corresponds to a longer apparent correlation length, indicating that the characteristic spacing between nanoscale features remains correlated over greater distances, whereas a broader peak indicates more rapidly decaying positional correlations. Comparing $\xi$ with $d$ therefore provides a relative measure of how far positional ordering persists: When $\xi$ is much larger than $d$, the characteristic spacing between nanoscale features remains relatively consistent across multiple neighboring features, indicating greater spatial ordering. In contrast, when $\xi$ is comparable to or smaller than $d$, the spatial correlations are limited, indicating a more irregular arrangement of nanoscale features. The half width at half maximum was used as the uncertainty of $q_0$. Because the Kratky weighting can shift the apparent peak position, $d$ and $\xi$ are used to track relative changes and trends across conditions rather than as absolute feature sizes.

The one-dimensional GIWAXS profiles, obtained by azimuthal integration as a function of the total scattering vector $|q| = \sqrt{q_r^2 + q_z^2}$, were fitted with Gaussian peak functions within selected $q$ windows using the SciAnalysis package[25] to obtain peak positions and intensities, with the intensity taken as the fitted Gaussian amplitude (peak height), and the crystalline phases were identified by comparison with reference patterns from the ICDD Powder Diffraction File (PDF), with the card numbers listed in **Figures S1** and **S2**.

For the post-hoc XANES analysis, the scans collected at each position were energy-calibrated against the corresponding metal-foil spectrum measured in transmission and merged in Athena.[26] The edge energy was taken as the maximum of the first derivative of the absorption spectrum. Each spectrum was normalized by subtracting a linear pre-edge background and scaling the edge step to unity with a post-edge polynomial. The white-line peak energy was defined as the energy of the maximum of the normalized absorption above the edge energy, and the normalized white-line height as the normalized absorption at that energy. Mn K-edge spectra of Sc/V-Mn/Sc and Ni and Cr K-edge spectra of Cr/Cu-Ni/Cr were compared with the corresponding metal-foil spectra to follow changes in oxidation state and local environment. In the tri-signal experiment, the Cr K-edge white-line peak energy and normalized height were each min-max scaled and combined into a white-line index.

## 2.6 Surface and cross-sectional characterization by electron microscopy

Cross-sectional morphology of the thin-film samples was examined using a dual-beam focused ion beam/scanning electron microscope (FIB-SEM; FEI Helios) at CFN, BNL. The same instrument was used to prepare lift-out specimens for STEM following standard procedures. Nanoscale characterization was performed using high-resolution analytical STEM on an FEI Titan Themis 200 kV TEM and an FEI Talos F200X operated at 200 kV. These measurements were conducted at the Advanced Science Research Center, City University of New York (CUNY) Graduate Center, and at CFN, BNL, respectively. STEM imaging, including high-angle annular dark-field (HAADF) imaging and energy-dispersive X-ray spectroscopy (EDS), was used to analyze both pristine and dealloyed samples. These measurements enabled visualization of thin-film nanostructures and mapping of elemental distributions produced during the dealloying process.

# 3. Results and discussion

## 3.1 Design and selection of thin-film dealloying model systems

This study investigated how distinct thermodynamic interactions, including intermetallic formation and solid-solution behavior, influence the onset of dealloying and subsequent nanostructure evolution. The thin-film configurations and material systems were selected to elucidate these effects. First, a sandwich-type C/A-B/C thin-film architecture was used throughout the study. In this sandwich configuration, the solvent metal C layer is placed above and below the parent alloy A-B film. The thickness of the C layers was constrained to ensure sufficient X-ray penetration through the thin-film stack under the grazing-incidence and glancing-angle geometries used for the X-ray scattering and absorption measurements. This configuration places the parent-alloy layer in contact with the solvent metal on both sides, enabling interdiffusion and dealloying reactions to proceed at both interfaces, thereby producing a symmetric reaction configuration that helps to confirm the dealloying mechanism. The solvent layers also separate the parent alloy from the ambient atmosphere and from the sapphire substrate, preventing direct oxidation of the parent alloy during thermal treatment.

The material systems were then selected based on accessible eutectic temperatures below 1000 °C to enable thermally activated solid-state dealloying within an experimentally practical temperature range. Specifically, Sc/V-Mn/Sc and Cr/Cu-Ni/Cr were selected as model systems to compare dealloying mechanisms and kinetic behavior in intermetallic-forming and solid-solution systems involving the dissolved element B and solvent metal C. These candidates follow a theoretical criterion based on pairwise mixing enthalpy,[27] in which the B-C interaction is expected to be more favorable than the A-B interaction, while the A-C interaction is relatively less favorable. For the Cr/Cu-Ni/Cr system, the pairwise mixing enthalpies are $\Delta H_{\mathrm{mix}} = +4.0$ kJ $\mathrm{mol}^{-1}$ for Cu-Ni, -7.0 kJ $\mathrm{mol}^{-1}$ for Ni-Cr, and +12.0 kJ $\mathrm{mol}^{-1}$ for Cu-Cr. For the Sc/V-Mn/Sc system, the corresponding values are -1.0 kJ $\mathrm{mol}^{-1}$ for V-Mn, -8.0 kJ $\mathrm{mol}^{-1}$ for Mn-Sc, and +7.0 kJ $\mathrm{mol}^{-1}$ for V-Sc. These pairwise mixing enthalpies provide a baseline for comparing the relative thermodynamic tendencies for dealloying in the two model systems. However, mixing enthalpy indicates only the sign and relative strength of the B-C affinity; it does not predict whether the dissolved element forms an ordered intermetallic compound or a solid solution with the solvent metal, which is determined by the B-C phase equilibria. The Mn-Sc binary system contains intermetallic compounds,[28] whereas Ni and Cr form a face-centered cubic (FCC) solid solution over a wide composition range.[29] Mixing enthalpy was therefore used as a first-pass screening criterion, consistent with data-driven approaches that combine enthalpy and solubility descriptors to identify dealloying candidates,[7] and the two systems were chosen so that the expected B-C product differs: an intermetallic for Sc/V-Mn/Sc and a solid solution for Cr/Cu-Ni/Cr. A more complete thermodynamic assessment would compare the Gibbs free energies of the initial alloy–solvent system and possible product phases at the treatment temperature and relevant compositions, while considering competition between solid-solution and intermetallic phases.

Laser-based thermal treatment was used to induce dealloying and nanostructure formation across a long stripe thin-film sample containing a continuous temperature gradient. Under ex-situ conditions, this geometry enabled a wide range of temperatures to be screened within a single specimen, providing an initial check of whether, and in which temperature ranges, transitions occur. Under in-situ conditions, time-resolved measurements enabled examination of how the system evolved at different temperatures over time. GISAXS/GIWAXS served as the primary characterization platform for AE, enabling real-time exploration of the high-dimensional parameter space and identification of target coordinates. These coordinates were then transferred to the complementary ex-situ XANES experiment, where sample twins were characterized at matched positions. This coordinate-synchronized multimodal workflow enables the dealloying system to be investigated from complementary materials perspectives, linking structural, morphological, and chemical behaviors. More importantly, it provides a foundation for future autonomous multimodal experiments in which signals from both GISAXS/GIWAXS and XANES can contribute directly to real-time decision-making, and in-situ measurements at both platforms can be autonomously coordinated within a unified experimental workflow. **Figure 1** illustrates the overall workflow, from the two model systems (**Figure 1a**) to the in-situ autonomous experiment (**Figure 1b**) and the cross-beamline XANES measurements (**Figure 1c**).

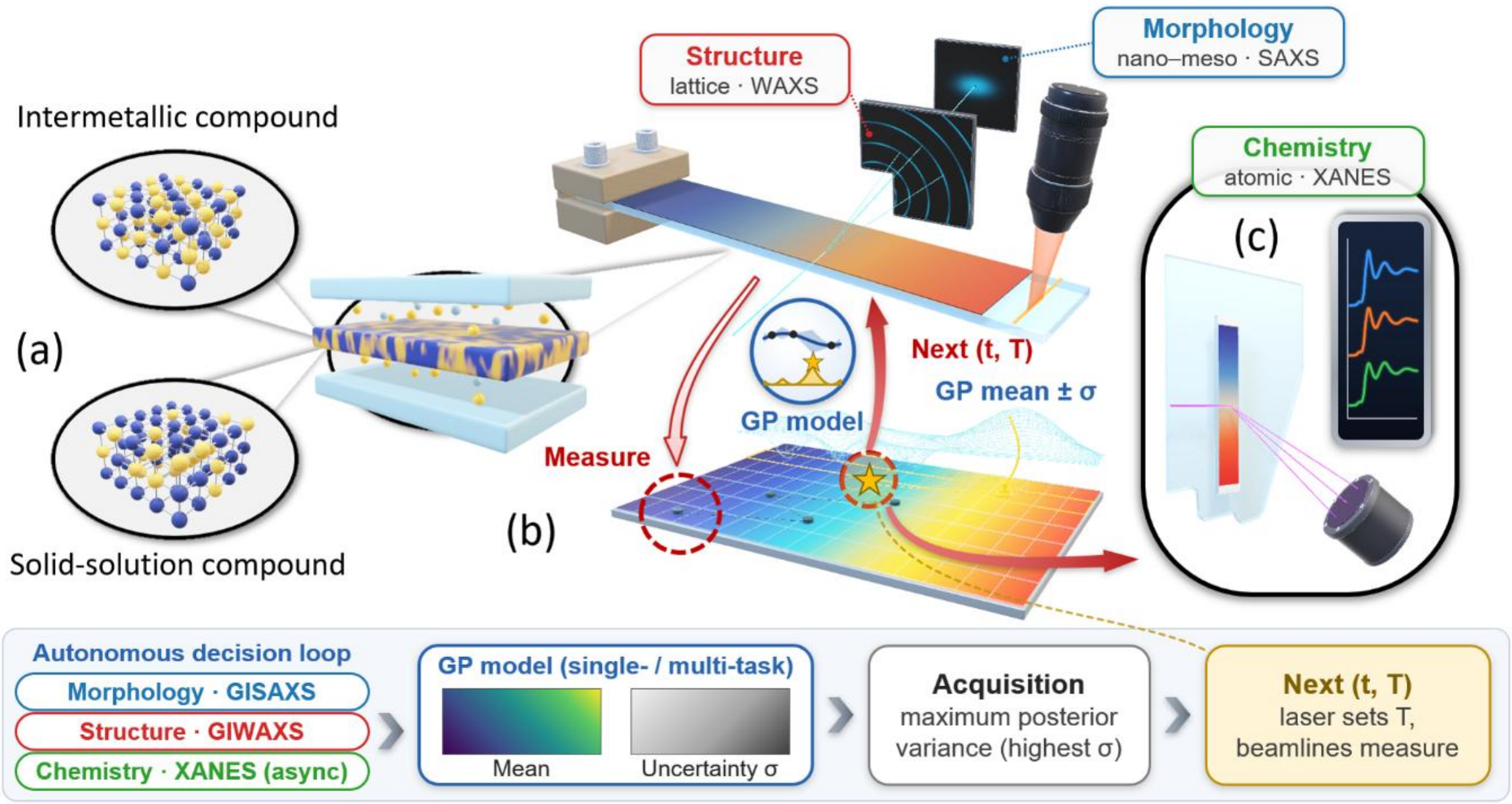

**Figure 1.** Thin-film dealloying model systems and the multimodal autonomous experimentation workflow. (a) Sandwich-type C/A-B/C thin films with intermetallic-forming and solid-solution-forming B-C pairs. (b) In-situ autonomous experiment. GISAXS and GIWAXS track the morphology (nano- to mesoscale) and structure (lattice scale) along a laser-induced temperature gradient. Each measurement updates a Gaussian-process (GP) model, which selects the next sample lateral position, which corresponding to processing temperature ($T$), and time ($t$) where the prediction is most uncertain. (c) XANES at a second beamline tracks the chemical state (atomic scale) of sample twins and can be incorporated into the GP model. Combining the three modalities links chemical, structural and morphological changes in a single decision loop.

## 3.2 Morphological and structural states after in-situ autonomous exploration

The analysis of each stripe along the temperature gradient after the in-situ autonomous exploration provides an overview of the morphological and structural states across the temperature parameter space, as shown in **Figure 2**. The end-state scans identify the temperature regimes in which morphological and structural changes occurred over the approximately 2 h exploration. Morphological evolution is first evaluated using GISAXS, which captures changes in nanoscale feature size, spacing, and scattering intensity as a function of treatment temperature. These morphology-sensitive signatures reveal whether nanostructure formation is promoted or suppressed and whether the resulting structures undergo coarsening under different thermal conditions.

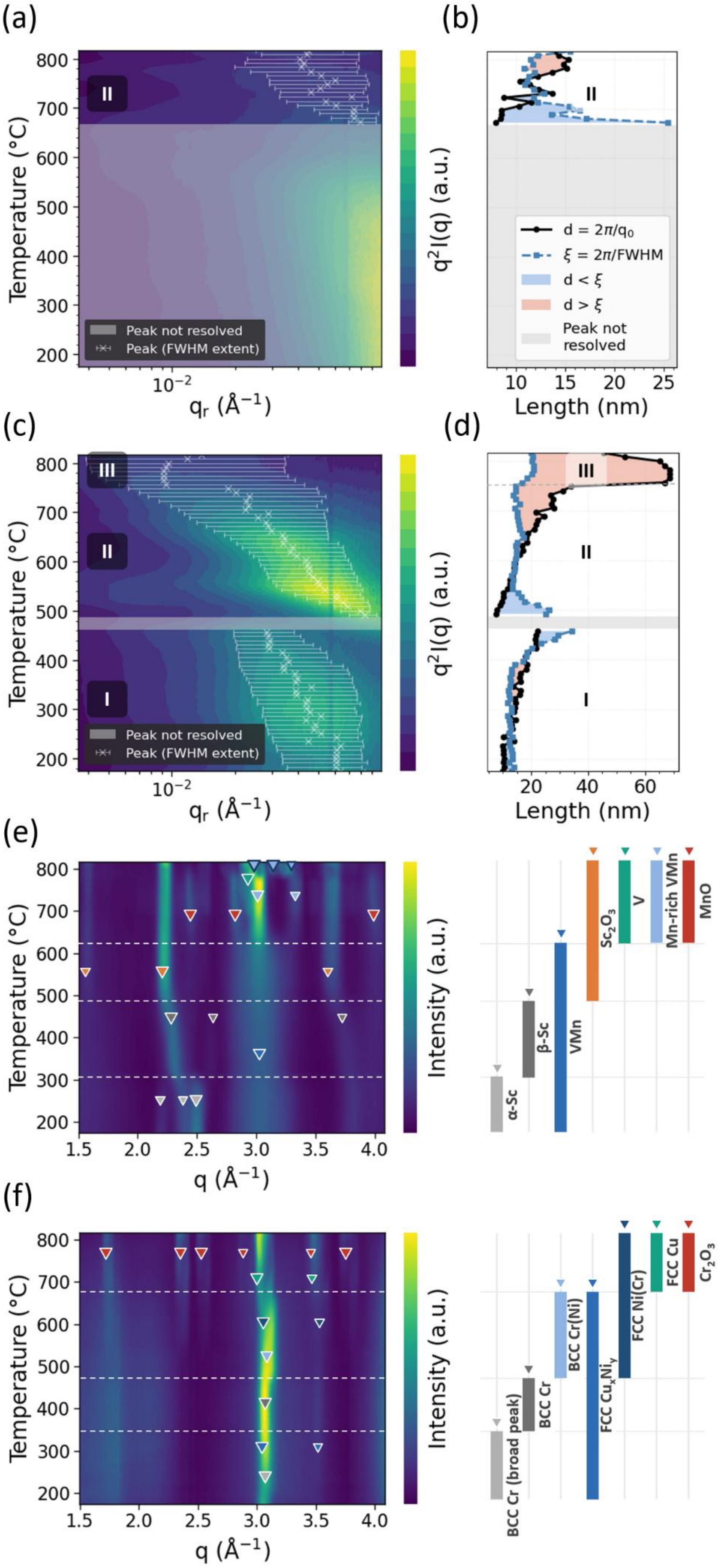

(a)
Temperature (°C)
800
700
600
500
400
300
200
II
Peak not resolved
Peak (FWHM extent)
$10^{-2}$
$q_r$ ($Å^{-1}$)
$q^2I(q)$ (a.u.)
(b)
II
$d = 2\pi/q_0$
$\xi = 2\pi/FWHM$
$d < \xi$
$d > \xi$
Peak not resolved
10 15 20 25
Length (nm)
(c)
Temperature (°C)
800
700
600
500
400
300
200
III
II
I
Peak not resolved
Peak (FWHM extent)
$10^{-2}$
$q_r$ ($Å^{-1}$)
$q^2I(q)$ (a.u.)
(d)
III
II
I
20 40 60
Length (nm)
(e)
Temperature (°C)
800
700
600
500
400
300
200
1.5 2.0 2.5 3.0 3.5 4.0
q ($Å^{-1}$)
Intensity (a.u.)
α-Sc
β-Sc
VMn
$Sc_2O_3$
V
Mn-rich VMn
MnO
(f)
Temperature (°C)
800
700
600
500
400
300
200
1.5 2.0 2.5 3.0 3.5 4.0
q ($Å^{-1}$)
Intensity (a.u.)
BCC Cr (broad peak)
BCC Cr
BCC Cr(Ni)
FCC $Cu_xNi_y$
FCC Ni(Cr)
FCC Cu
$Cr_2O_3$

**Figure 2.** GISAXS/GIWAXS characterization of the end state of the in-situ autonomous experiment for Sc/V-Mn/Sc (a, b, e) and Cr/Cu-Ni/Cr (c, d, f) thin films along the temperature gradient. (a, c) GISAXS feature evolution; cross markers and error bars represent the peak positions and FWHM of the found peaks. (b, d) Plots of the corresponding characteristic length ($d$), and the correlation length ($\xi$) with respect to temperature. Roman numerals I–III mark the three regimes: I. coarsening of the as-deposited nanostructure, II. formation of a new, finer nanostructure, and III. irregular coarsening. (e, f) GIWAXS patterns showing the temperature-dependent phase evolution, with the identified material phases. Markers indicate reference peak positions, and dark-outlined Mn-rich markers in (e) denote a tentative β-Mn-type phase above 780 °C.

**Figure 2a-d** show the temperature-dependent GISAXS evolution of the Sc/V-Mn/Sc and Cr/Cu-Ni/Cr systems, respectively. Based on the evolution of the characteristic scattering peak and of the correlation length ($\xi$) relative to the characteristic length ($d$), the three regimes were identified: coarsening of the as-deposited nanostructure (regime I), nucleation of a new, finer nanostructure (regime II), and irregular coarsening (regime III). Peak positions and characteristic lengths were obtained from one-dimensional GISAXS profiles derived from two-dimensional scattering patterns.

In Sc/V-Mn/Sc (**Figure 2a, b**), an increase in scattered intensity toward the high-$q$ limit was observed below 670 °C, suggesting features finer than the accessible length scale. Above 670 °C, the system shows high local ordering and a small characteristic length, with $\xi$ extending over several characteristic lengths, consistent with the uniform nucleation of a new, finer nanostructure (regime II); no regime I coarsening is observed in this system. Above 750 °C, the characteristic length increases while the local ordering decreases, suggesting the growth of isolated nanoscale domains.

In contrast, the Cr/Cu-Ni/Cr system (**Figure 2c, d**) passes through all three regimes. In regime I (about 200 °C to 465 °C), the as-deposited nanostructure coarsens while $\xi$ remains comparable to $d$, indicating short-range positional ordering with correlations predominantly between nearest neighbors; $\xi$ increases briefly just before the characteristic peak disappears. During the transition from regime I to regime II (about 465 °C to 490 °C), no characteristic peak is resolved, indicating that the regime I structure dissolves or loses its order before a new structure forms. In regime II (about 490 °C to 755 °C), a finer nanostructure forms, with $\xi$ several times greater than $d$, suggesting the formation of a relatively uniform, spatially correlated nanostructure. As this structure coarsens, $d$ grows faster than $\xi$, and $\xi$ becomes comparable to $d$ by about 600 °C, indicating that the structure loses order as it grows. In regime III (above about 755 °C), $d$ increases sharply while $\xi$ remains nearly constant, so that $\xi$ becomes smaller than $d$, indicating that the characteristic spacing between nanoscale features increases without a corresponding increase in the spatial extent of ordering, consistent with increasingly irregular nanostructures during coarsening.

Complementary to the GISAXS analysis of nanoscale morphology, the simultaneously collected GIWAXS data provide information on structural evolution to identify crystalline phases, phase transformations, and potential reaction products associated with the dealloying transition. Zoomed-in views of the GIWAXS patterns in **Figure 2e, f**, with phase identification against reference patterns, are provided in **Figures S1** and **S2**. In the Sc/V-Mn/Sc system (**Figure 2e**), the pristine V-Mn phase gradually transforms into V, a Mn-rich phase, and MnO above 600 °C. Meanwhile, Sc transforms from α-Sc to β-Sc at 300 °C and subsequently forms a stable phase as $Sc_2O_3$ at 500 °C, suggesting limited interaction between the dealloying agent, Sc, and the V-Mn parent-alloy layer during heating. At approximately 800 °C and above, further phase evolution occurs, and additional reflections are tentatively attributed to a Mn-rich phase with a β-Mn-type structure.

In contrast, the Cr/Cu-Ni/Cr system (**Figure 2f**) shows clear interaction and interdiffusion between the Cr solvent layers and the Cu-Ni parent alloy during heating. At low treatment temperatures, the Cr layers retain diffraction features characteristic of the as-deposited nanocrystalline microstructure. The broad Cu-Ni (200) and broad BCC Cr (110) peaks in the lower temperature range (below 450 °C) suggest that the nanoscale domains observed at this lower temperature range by GISAXS are nanocrystalline, although GIWAXS alone cannot determine whether these domains originate from the Cu-Ni parent alloy or the Cr layers. At approximately 500 °C, the GIWAXS pattern shows the coexistence of the FCC Ni-rich (111) and body-centered cubic (BCC) Cr-rich (110) primary peaks near $q \approx 3.0$ $Å^{-1}$. In the higher temperature range (about 500 °C to 650 °C), the apparent peak maximum of these overlapping reflections shifts toward higher $q$, while the intensity of the FCC Ni-rich (200) peak near $q \approx 3.5$ $Å^{-1}$ decreases. The apparent shift in the overlapping peak position may be consistent with contraction of the Cr-rich lattice associated with Ni incorporation into the Cr-rich phase, suggesting a solid-state dealloying process;[30] however, the overlapping FCC and BCC reflections complicate its interpretation. Complementary chemical and elemental evidence is therefore required to confirm this interdiffusion. Above 650 °C, Cr oxidation becomes evident, and the FCC Ni-rich peak shifts slightly toward lower $q$, consistent with lattice expansion that may accompany Cr incorporation.[31] Above 700 °C, FCC Cu-rich and $Cr_2O_3$ phases dominate the system, accompanied by a minor Cr-containing FCC Ni-rich phase. By integrating the temperature gradient with the GISAXS-derived morphological information and GIWAXS-derived structural information, the extended-treatment maps establish reference states for evaluating candidate dealloying processes after the 2 h thermal treatment.

## 3.3 Autonomous exploration of early-stage morphological transitions

Although the end-state scans identify the temperature range associated with dealloying-related transitions, they do not establish when the transitions begin or how rapidly they evolve. To address this temporal dimension, the onset and kinetics of dealloying were mapped across a two-dimensional time-temperature parameter space using AE. The radius of gyration ($R_g$), obtained in real time by Guinier analysis of the GISAXS linecuts, was used to guide the in-situ autonomous measurements for Sc/V-Mn/Sc. For Cr/Cu-Ni/Cr, both the GISAXS-derived $R_g$ and the GIWAXS Ni (200) peak position were used jointly to guide autonomous measurement selection in a dual-signal exploration (**Section S3**). No specific target value was preselected, allowing morphological changes to be assessed across the sampled conditions.

Because Guinier analysis assumes dilute, non-interacting scatterers, the real-time $R_g$ model of these dense nanostructures showed stripe-like discontinuities rather than smooth variation and contained several out-of-range fits (**Figure S3**); the characteristic-length map for Sc/V-Mn/Sc was reconstructed by post-hoc model-free peak finding and GP regression, following the workflow shown in **Figure 3a,** using the GISAXS patterns collected at the autonomously selected conditions. GP regression was used to reconstruct a continuous time-temperature response surface from the irregularly sampled measurements while accounting for their uncertainty, enabling transition regions to be identified and temporal and temperature derivatives to be estimated. The resulting map for Sc/V-Mn/Sc is shown in **Figure 3b. The reconstructed characteristic length** increases slightly with temperature but appears nearly constant over time. However, because only a limited number of GISAXS measurements yielded resolvable scattering peaks, the available data do not allow a reliable determination of the time dependence of morphological evolution. The temperature derivative calculated from the map in **Figure 3b** shows only a weak increase above 600 °C (**Figure S4a)**, making the onset of the morphological transition difficult to identify in this system. The extracted characteristic lengths remain below approximately 10 nm ($d = 2\pi/q_0$), indicating a characteristic spacing on the order of 10 nm or less rather than necessarily the size of individual nanoscale domains. In contrast, the characteristic length in the Cr/Cu-Ni/Cr system (**Figure 3c**) initially increases abruptly from 10 nm to approximately 50 nm above 700 °C, which appears as a sharp positive band in the temperature derivative (**Figure S4b)**, and subsequently exceeds 60 nm with increasing treatment time. In **Figure 3d**, the time-derivative map further reveals a region of faster growth above 700 °C after about 2000 seconds.

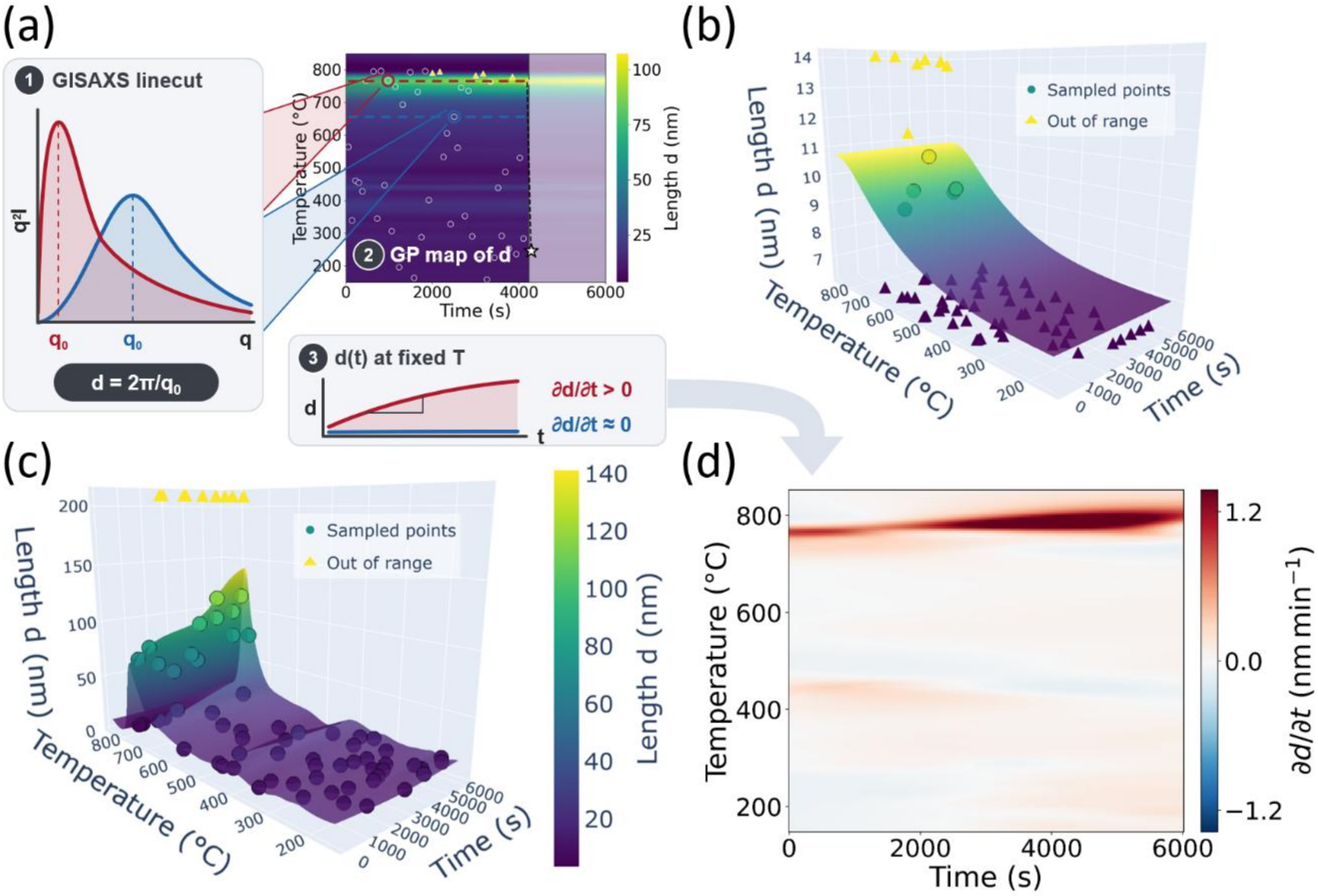

**Figure 3.** In-situ autonomous exploration driven by the GISAXS radius of gyration, alone for Sc/V-Mn/Sc and together with the GIWAXS Ni (200) peak position for Cr/Cu-Ni/Cr. Post-hoc analysis extracts the characteristic length $d$ by model-free peak finding and uses the Gaussian-process (GP) regression to obtain a smooth posterior mean map. (a) Schematic of the analysis. (1) The GISAXS linecut in the Kratky representation $q^2I(q)$ at each sampled point gives the peak position $q_0$ and $d = 2\pi/q_0$. (2) GP regression of these values gives the mean map of $d$. (3) The rate of change of $d$ with time at a fixed temperature gives $\partial d/\partial t$, and repeating this over all $(t, T)$ gives a time-derivative map of $d$. Characteristic length 3D maps for (b) Sc/V-Mn/Sc and (c) Cr/Cu-Ni/Cr. (d) Time derivative, $\partial d/\partial t$, of the GP map in (c), showing the rate of change of the characteristic length with time. Circles mark the autonomously sampled conditions, and triangles mark measurements whose extracted values fall outside the color-bar range of the GP-predicted surface.

Overall, the GISAXS results reveal a clear temperature-dependent morphological transition followed by continued time-dependent coarsening in Cr/Cu-Ni/Cr, whereas the morphological evolution in Sc/V-Mn/Sc could not be reliably resolved from the available scattering data, likely due to the small characteristic length scales and the limited number of resolvable scattering peaks. Complementary GIWAXS, XANES, and electron microscopy results further reveal that Sc/V-Mn/Sc undergoes oxidation-driven phase separation rather than the intended solid-state dealloying.

## 3.4 Structural evolution during early-stage dealloying

The relationship between the underlying phase transformations and the observed morphological evolution was examined by tracking changes in the crystalline phases as a function of temperature and time with in-situ autonomous GIWAXS. For autonomous GIWAXS exploration, characteristic diffraction peaks were selected from the as-deposited films (**Figure S5**) to track structural changes during thermal treatment. The initial patterns show a broad V-Mn peak for Sc/V-Mn/Sc and a broad FCC Cu-Ni peak with BCC Cr peaks for Cr/Cu-Ni/Cr and serve as the structural baseline for both AE explorations.

For the Sc/V-Mn/Sc system, the exploration was driven by a fitting criterion at $q = 3.05$ $Å^{-1}$ with a range of $\pm 0.25$ $Å^{-1}$ to track the pristine V-Mn phase. Because the real-time fit within this window could not follow the V-Mn peak once it was replaced by the V (110) peak at high temperature (**Figure S6a, b)**, the post-hoc position map was obtained by refitting the recorded patterns at $q = 3.00$ $Å^{-1}$ within $\pm 0.30$ $Å^{-1}$, a window that covers both the V-Mn and metallic V peaks. As shown in **Figure 4a**, the fitted peak position remains near $q \approx 2.96$ $Å^{-1}$ to $2.98$ $Å^{-1}$ below 600 °C across all heating times, attributed to the broad V-Mn peak. Above 700 °C, the fitted peak around $q = 2.93$ $Å^{-1}$ matches V (110), consistent with the formation of metallic V, as also supported by the phase identification in **Figure 2e**. The V-associated signal persists across the measured treatment times (**Figure 4c**), consistent with separation of V from the parent V-Mn phase. The intensity map in **Figure 4b** shows that the V (110) peak becomes prominent above 650 °C. At approximately 750 °C, its fitted intensity initially decreases and then increases with heating time. The corresponding derivative map (**Figure 4d**) highlights this change in trend. Temperature derivatives of the position and intensity maps for both systems are provided in **Figure S7**. These observations link the emergence of metallic V with morphological evolution over the measured time-temperature range.

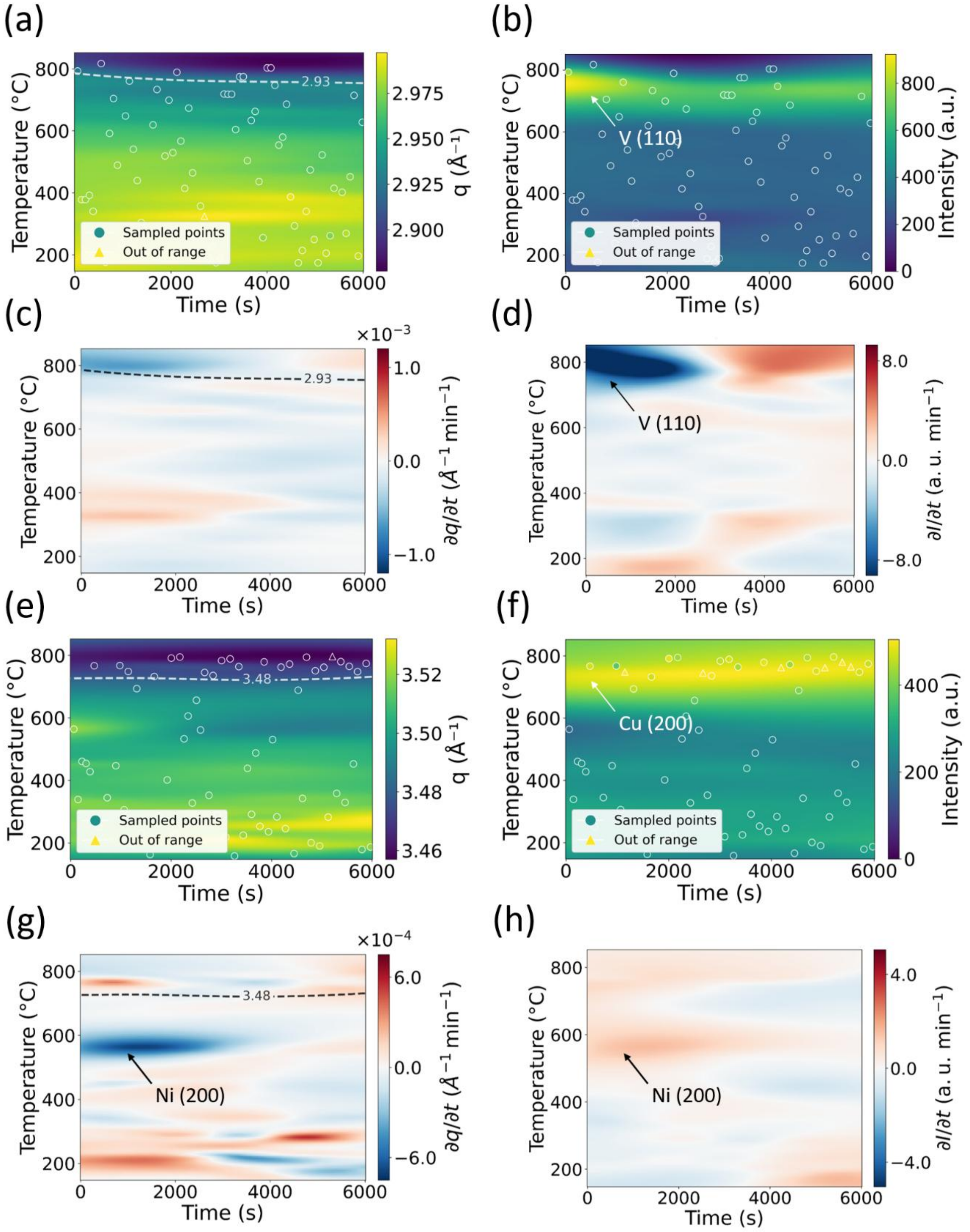

**Figure 4.** In-situ autonomous exploration driven by the GIWAXS V-Mn peak position for Sc/V-Mn/Sc and by the Ni (200) peak position together with the GISAXS radius of gyration for Cr/Cu-Ni/Cr. All maps are post-hoc GP maps (**Section 2.5**). Panels (a–d) show the Sc/V-Mn/Sc thin film, and panels (e–h) show the Cr/Cu-Ni/Cr thin film. Panels (a, b, e, f) are 2D maps of the peak position and intensity, and panels (c, d, g, h) are the time derivatives ($\partial q/\partial t$ and $\partial I/\partial t$) of the corresponding 2D maps, presenting the time-dependent structural changes. Arrows indicate the V (110), Cu (200), and Ni (200) features discussed in the text, and markers are as in **Figure 3**. The dashed lines in (a, c) and (e, g) mark the reference peak positions of metallic V (110) at $q = 2.93$ $Å^{-1}$ and metallic Cu (200) at $q = 3.48$ $Å^{-1}$, respectively.

In contrast, the Cr/Cu-Ni/Cr exploration was driven jointly by the GISAXS radius of gyration and the Ni (200) peak at $q = 3.55$ $Å^{-1}$ with a range of $\pm 0.15$ $Å^{-1}$ to avoid overlap with the main Cr peaks. For **Figure 4e, f**, the recorded patterns were refit at $q = 3.52$ $Å^{-1}$ within $\pm 0.20$ $Å^{-1}$ to follow the peak shift. As shown in **Figure 4e**, at low temperatures, the signal is dominated by the as-deposited Ni-rich Cu-Ni parent alloy. With increasing temperature, the fitted peak shifts toward lower $q$, reaching the Cu (200) position at $q = 3.48$ $Å^{-1}$. The intensity map (**Figure 4f)** shows a decrease in the fitted Ni (200) peak intensity near 500 °C to 600 °C, followed by a stronger Cu-rich (200) feature at higher temperatures. This growing Cu-rich signal indicates that the parent-alloy layer becomes increasingly Cu-rich as Ni is depleted from the layer. The peak-position derivative map (**Figure 4g**) highlights a rapid shift of the fitted (200) peak toward lower $q$ near 500 °C to 600 °C. This shift may reflect both Ni diffusion out of the Cu-Ni parent alloy, leaving an increasingly Cu-rich FCC phase, and Cr incorporation into the parent alloy. Their individual contributions cannot be distinguished because of the overlapping FCC diffraction signals. Elemental mapping is therefore required to confirm both Ni and Cr interdiffusion. The intensity derivative map (**Figure 4h**) further reveals the rate of change of the fitted FCC (200) peak intensity, which may reflect changes in the relative contributions of Ni-rich and Cu-rich FCC phases as Ni diffuses out of the parent alloy, potentially accompanied by structural changes associated with Cr incorporation.

Notably, GIWAXS reveals structural changes in Cr/Cu-Ni/Cr beginning around 500 °C to 600 °C, preceding the pronounced increase in characteristic length detected by GISAXS above approximately 700 °C (**Figure 3c**). These observations suggest that the underlying phase transformations precede and potentially drive the subsequent morphological evolution, highlighting the importance of combining GIWAXS and GISAXS to capture different stages of the dealloying process. The offset of about 100 °C to 200 °C between the structural and morphological responses would not be resolved by either technique alone, and it identifies a processing window in which the dealloying pathway can be selected before the nanostructure coarsens.

### 3.5 Chemical-state evolution across critical dealloying transitions

While GIWAXS reveals phase transformations in both systems, it remains unclear whether these changes result from interactions between the parent-alloy and solvent elements or from oxidation. XANES measurements were therefore used to examine the chemical states and local atomic environments of Mn and Ni, providing further insight into the underlying transformation pathways.

To address this question, sample twins that had been ex-situ treated for discrete durations of 300 seconds, 600 seconds, 1200 seconds, 1800 seconds, 3600 seconds, and 5400 seconds were simultaneously characterized by XANES at the BMM beamline, concurrently with the in-situ autonomous GISAXS/GIWAXS experiments at CMS, forming a real-time multimodal characterization workflow. When the autonomous workflow selected a new measurement point near one of these treatment durations, the corresponding coordinate on the sample twin was aligned for the absorption measurement. **Figure 5** presents the XANES results for both material systems.

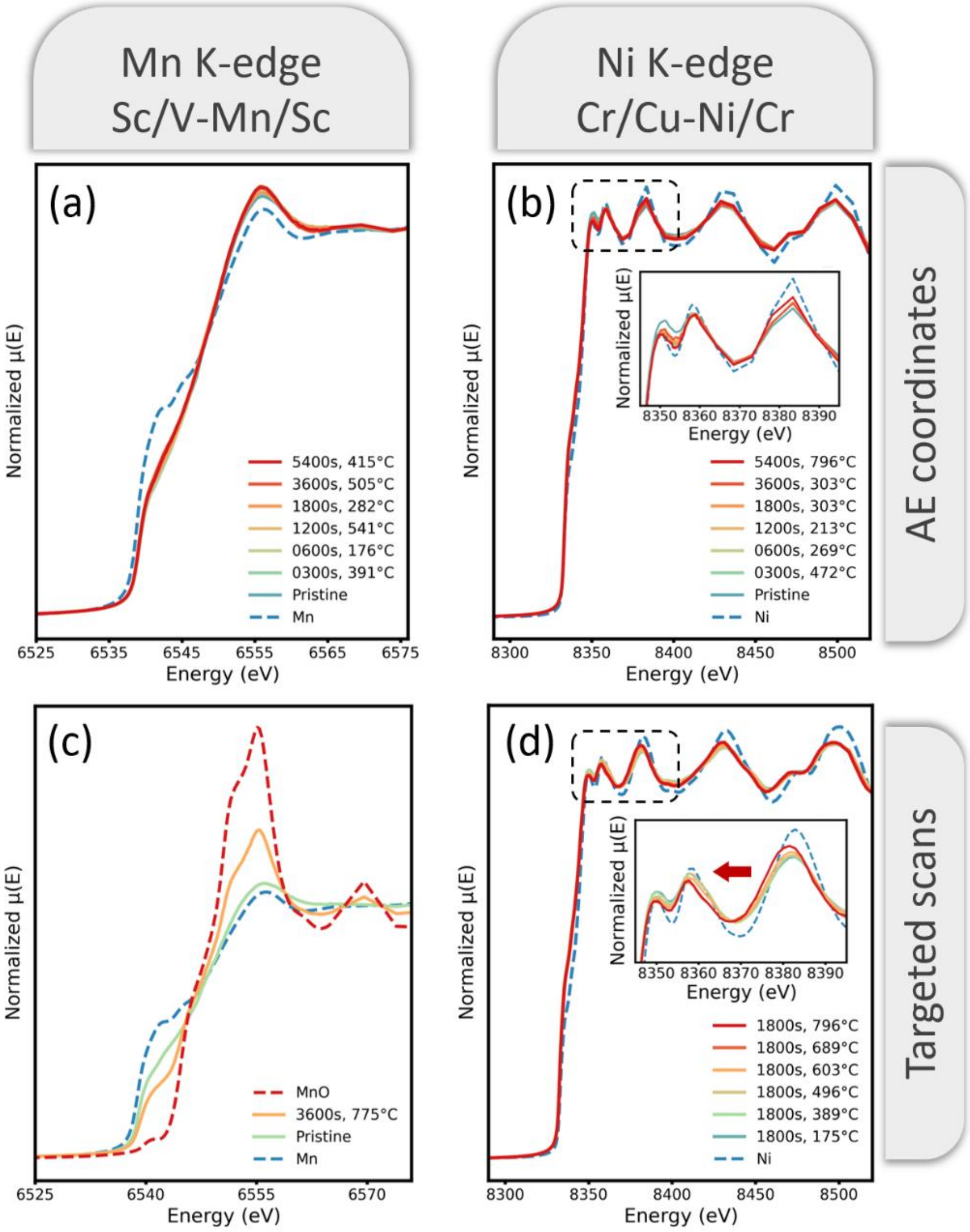

**Figure 5.** Evolution of chemical states measured by XANES analysis. Spectra were collected at the Mn and Ni K-edges on (a) Sc/V-Mn/Sc and (b) Cr/Cu-Ni/Cr thin films, respectively, on sample twins pre-treated for 300 seconds to 5400 seconds. Further measurements at each edge covered (c) a higher-temperature spot and (d) a finer energy scan to identify feature variations.

In the Sc/V-Mn/Sc system shown in **Figure 5a**, Mn remains in the unreacted V-Mn parent alloy across all investigated treatment durations below 600 °C. The Cr/Cu-Ni/Cr system shown in **Figure 5b** shows no significant time-dependent changes; however, slight variations in the post-edge features are observed with changing temperature, indicating changes in the local atomic environment. Guided by the GISAXS and GIWAXS results, additional measurements were performed at key temperatures for both candidate systems. As shown in **Figure 5c**, Mn in the Sc/V-Mn/Sc system transforms into MnO above 700 °C. By contrast, the Ni absorption feature in the Cr/Cu-Ni/Cr system shifts consistently toward lower energy with increasing temperature, as shown in **Figure 5d**. This shift indicates a change in the local coordination environment that is consistent with the incorporation of Cr into the FCC Ni-rich phase, as presented previously in XANES simulation,[32] while Ni remains in a metallic state. Together, these results provide chemical-state evidence for the distinct pathways in both systems, as suggested by GISAXS and GIWAXS. In Sc/V-Mn/Sc, the formation of MnO indicates that the observed phase separation is associated with oxidation rather than the intended Sc-mediated dealloying. In Cr/Cu-Ni/Cr, the persistence of metallic Ni and changes in its local atomic environment are consistent with interdiffusion-driven structural evolution preceding the pronounced morphological changes observed by GISAXS. These interpretations were further examined through elemental mapping.

## 3.6 Local validation of nanostructure evolution

The critical time-temperature conditions for the observed morphological changes, structural evolution and phase transformations were identified by combining post-treatment characterization with in-situ AE coordinated between two beamlines. Neither approach alone would have resolved these conditions. These conditions were then used to guide targeted electron microscopy characterization with local analysis. Cross-sectional SEM images of the as-deposited films and of films treated at two temperatures beyond the critical transitions are shown in **Figure 6a-f**. In their as-deposited states (**Figure 6a, d**), the Sc/V-Mn/Sc and Cr/Cu-Ni/Cr thin films show flat trilayer structures with a homogeneous parent-alloy layer sandwiched between the solvent-metal layers. After the critical transitions, significant contrast develops within the parent-alloy layer of the Sc/V-Mn/Sc system (**Figure 6b, c**) and at the interface between the parent alloy and solvent metal in the Cr/Cu-Ni/Cr system (**Figure 6e, f**). The Sc/V-Mn/Sc thin film contains discrete dark regions dispersed throughout the parent-alloy layer, whereas the Cr/Cu-Ni/Cr thin film develops an interconnected, bicontinuous contrast that extends from the interface into the Cr layers. With increasing temperature, the interfacial features in Cr/Cu-Ni/Cr grow (**Figure 6e, f**), whereas the dark regions in Sc/V-Mn/Sc remain similar in size (**Figure 6b, c**). These local observations are consistent with the temperature-dependent characteristic lengths obtained by GISAXS (**Figure 2b, d**).

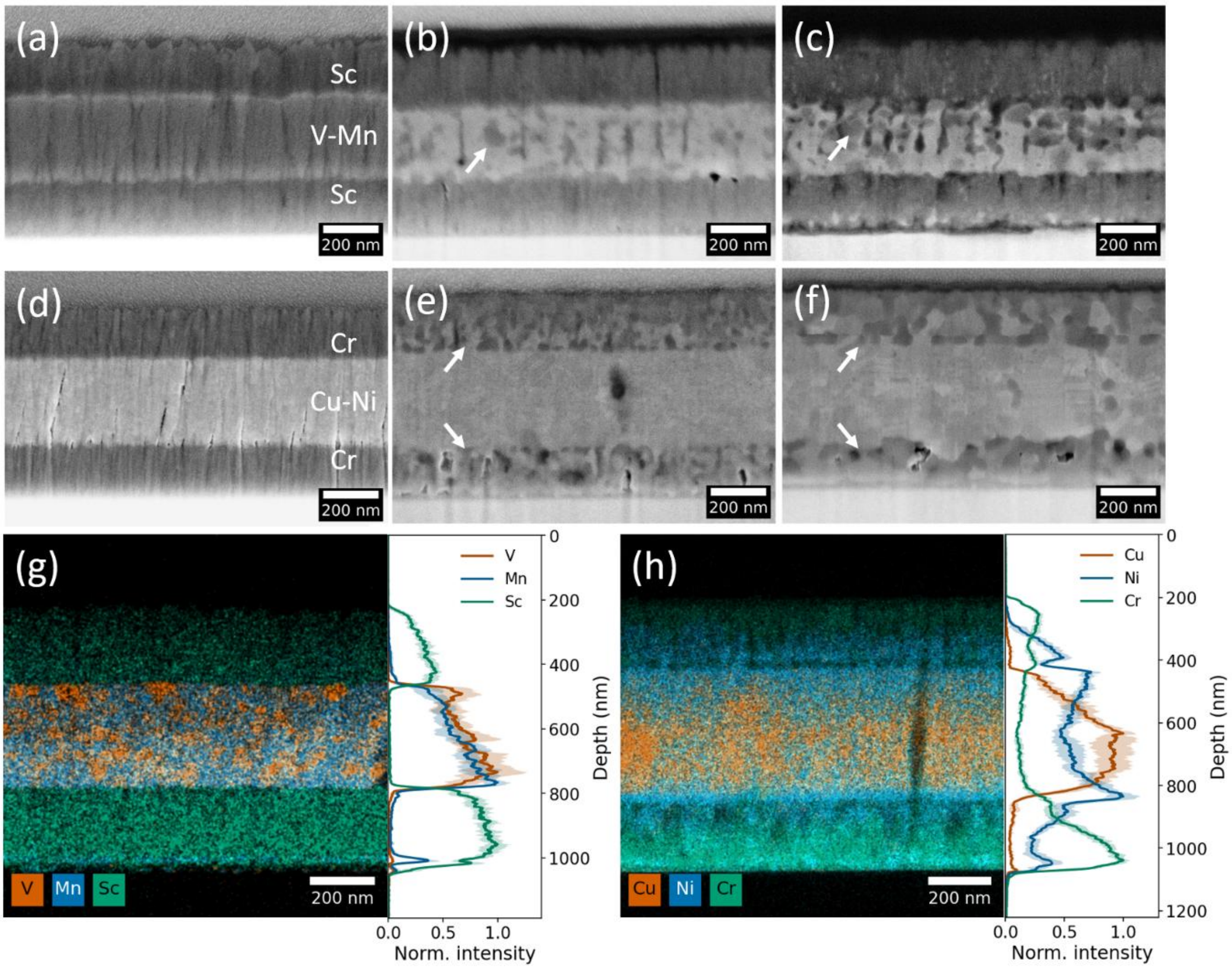

**Figure 6.** Local analysis of the cross-sectional images of (a–c) Sc/V-Mn/Sc at room temperature and after treatment at 753 °C and 796 °C, respectively, and (d–f) Cr/Cu-Ni/Cr at room temperature and after treatment at 689 °C and 747 °C, respectively. White arrows indicate representative dark regions in (b, c) and bicontinuous interfacial features in (e, f). Elemental distribution analysis of (g) Sc/V-Mn/Sc treated at 753 °C and (h) Cr/Cu-Ni/Cr treated at 689 °C, with the corresponding depth profiles. Each EDS map was divided into ten vertical strips (about 120 nm wide); solid lines show the mean strip profile, normalized to its maximum for each element, and shaded bands show ±1 standard deviation across the strips, representing the lateral variation at each depth.

STEM-EDS measurements were performed to determine the elemental distributions underlying these morphological changes. The elemental maps in **Figure 6g** reveal separation of the V and Mn phases in the Sc/V-Mn/Sc system, with disconnected V-rich regions distributed within a Mn-rich matrix. Consistent with this separation, the V and Mn depth profiles show broader lateral-variation bands than the Sc profile. In the Cr/Cu-Ni/Cr thin film, as shown in **Figure 6h**, Ni diffuses out of the parent-alloy layer and into the solvent-metal layer. Unlike the uniformly broad V and Mn bands in Sc/V-Mn/Sc, the lateral variation of the Cu and Ni profiles is confined to the center of the parent-alloy layer, suggesting that Cu-Ni separation persists mainly in the layer interior, whereas the regions near the interfaces lose Ni uniformly as it diffuses into the Cr layers. The depth profile also indicates diffusion of Cr into the parent-alloy layer; however, Ni diffusion accounts for most of the observed morphological evolution. The compositional heterogeneity within the parent-alloy layer may indicate the formation of finer Cu-rich domains within the central portion of the parent alloy, and Cr-Ni-rich nanoscale domains at the interface between the Cu-Ni parent alloy and the Cr solvent layers. Higher-resolution STEM-EDS characterization would be needed to confirm the formation of these domains.

## 3.7 Cross-beamline multimodal autonomous exploration of dealloying transitions

While the preceding experiments used complementary X-ray measurements to interpret the transformation pathways, the next step was to integrate chemical-state information directly into autonomous decision-making, enabling the exploration to respond to correlated chemical, structural, and morphological changes. To extend this approach toward real-time multimodal characterization, gpCAM-driven autonomous experiments were performed at two beamlines on twin Cr/Cu-Ni/Cr samples with a temperature gradient, with GISAXS/GIWAXS collected simultaneously at CMS and Cr K-edge XANES collected at BMM. The Cr K-edge was selected because the XANES acquisition had to be shortened, by limiting the integration time, energy interval, and energy range, to keep pace with the exploration at CMS. Under these conditions, the Ni K-edge showed no significant change, whereas the Cr K-edge provided a clear transition, even though Cr is ultimately oxidized. GISAXS, GIWAXS, and XANES were modeled jointly by a multi-task GP in gpCAM, with the XANES spectra from BMM incorporated asynchronously as they became available, so that decision-making was extended across the two beamlines, as detailed in **Section S3**. Each modality was then summarized as a GP map over the same time-temperature window of 0 seconds to 6000 seconds and 150 °C to 850 °C. During the real-time exploration, the GISAXS response was the radius of gyration from Guinier analysis, the GIWAXS response was obtained by peak fitting at $q = 3.05$ $Å^{-1}$ within $\pm 0.25$ $Å^{-1}$, and the XANES response was the white-line peak energy. Although the Cu-Ni and Cr peaks overlap near $q = 3.05$ $Å^{-1}$, the transition within this window remains resolvable, and the Cu-rich signal remaining at later stages indicates when the remaining A element becomes prominent. This signal is one indication of dealloying, although it does not by itself establish a bicontinuous structure. For the post-hoc maps in **Figure 7a**, the GISAXS data were reanalyzed with the model-free characteristic length, the GIWAXS patterns were refitted within the same $q$ range, and a XANES white-line index was defined as $\sqrt{E'^2 + \mu'^2}$, where $E'$ and $\mu'$ are the min-max-scaled white-line peak energy and normalized white-line height. This index was used to better capture the transition from metallic Cr to Cr oxide and possible intermediate states associated with Ni incorporation into Cr. The individual GP maps with the sampled conditions and representative Cr K-edge spectra illustrating how the white-line peak energy and height were extracted are provided in **Figure S8**.

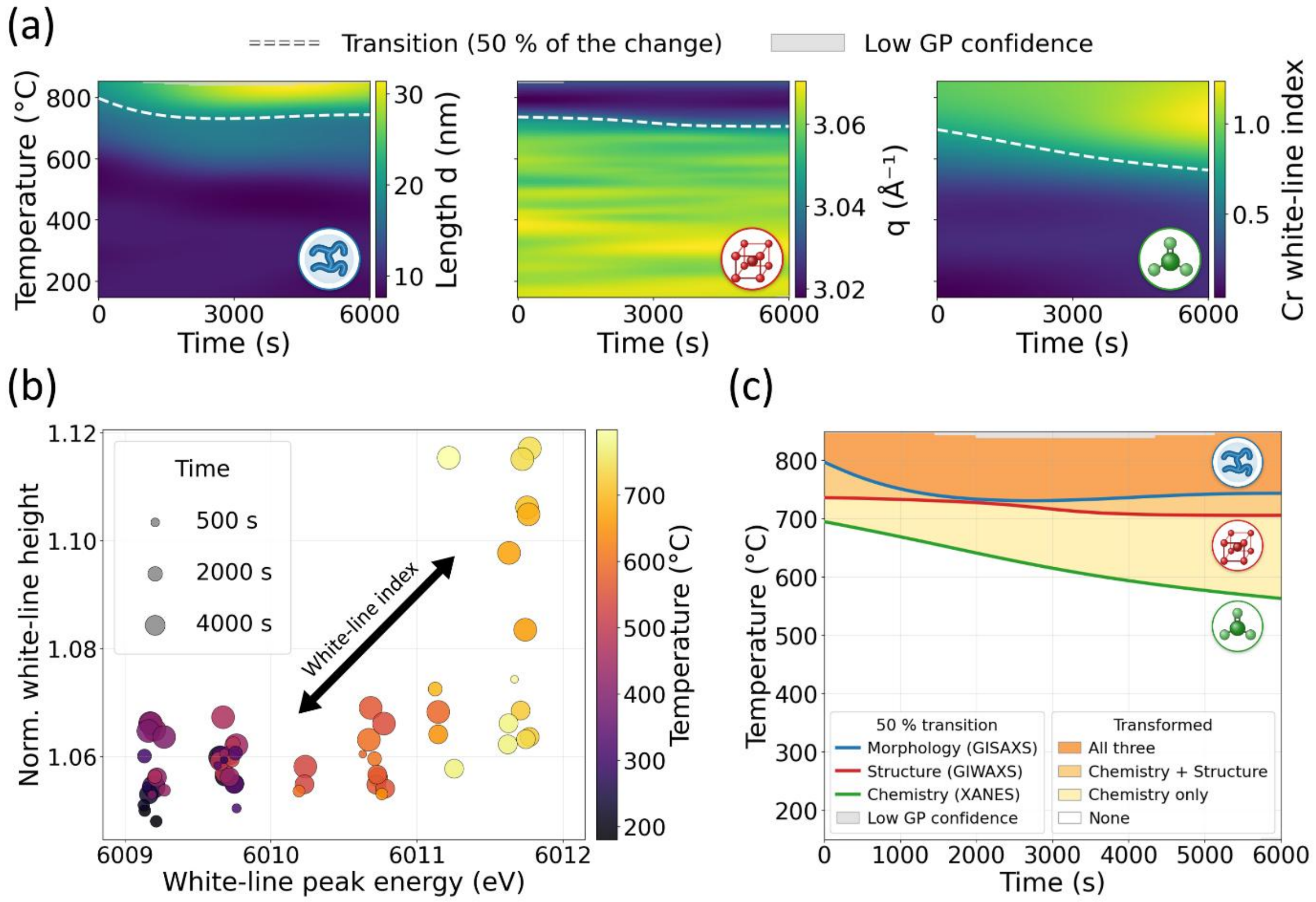

**Figure 7.** Multimodal autonomous exploration across two beamlines on Cr/Cu-Ni/Cr sample twins. (a) Post-hoc GP maps of (left) the model-free GISAXS characteristic length $d$, (center) the GIWAXS peak position $q$ and (right) the Cr K-edge XANES white-line index at the autonomously selected conditions. The corner symbols identify the modality, with blue for morphology (GISAXS), red for structure (GIWAXS) and green for chemistry (XANES), and the same symbols and colors label the transition lines in (c). (b) White-line peak energy and normalized height for all measured conditions. (c) Transition boundaries of the morphology (GISAXS), structure (GIWAXS) and chemistry (XANES) signals on a common time-temperature grid, with shading indicating which signals have transformed. In (a) and (c), each line marks where a signal reaches 50 % of its full change in this run, and gray areas indicate low GP confidence.

The distribution of the white-line peak energy and normalized height across the measured conditions is shown in **Figure 7b**, illustrating why both quantities contribute to the white-line index. Conditions in the lower left of the distribution, with low peak energy and height, correspond to predominantly metallic Cr, whereas those in the upper right, with a larger index, indicate a greater fraction of Cr oxide. Intermediate values appear mainly around 500 °C to 600 °C, before Cr oxide is observed, and may reflect changes in the local Cr environment associated with Cr-Ni interdiffusion, although the contributions from changes in Cr oxidation cannot be excluded. By placing the three maps on this common time-temperature grid (**Figure 7c**), the dealloying transition can be followed from complementary perspectives, namely the characteristic length of the evolving morphology from GISAXS, the main diffraction peak from GIWAXS, and the Cr chemical state from XANES.

The transition boundaries from the three modalities highlight the different time-temperature conditions associated with chemical-state, structural, and morphological changes during the dealloying process. The chemical boundary from XANES slopes toward lower temperatures with increasing heating time, indicating a time-dependent, thermally activated change in the Cr chemical state that is limited by kinetics. In contrast, the structural boundary from GIWAXS at approximately 700 °C to 735 °C and the morphological boundary from GISAXS at approximately 740 °C are nearly flat, indicating temperature thresholds above which the change occurs within the first minutes of heating and below which the corresponding signals show limited changes within the explored heating-time window. The flat GISAXS boundary does not imply that morphological evolution stops, since the characteristic length continues to increase above this boundary. Where a boundary meets the $t = 0$ axis, the positions at higher temperatures had already passed the halfway point at the first measurement, indicating that the change occurred faster than the time resolution or during the initial heating. Where and when each type of change occurs can thus be identified without requiring every technique to measure the same point, which provides a general route to correlating chemical, structural, and morphological evolution across beamlines.

## 3.8 Mechanistic insights into dealloying transitions and nanostructure evolution across the time-temperature parameter space

Autonomous exploration of the time-temperature parameter space, combined with multimodal measurements at the same coordinates, suggests two distinct mechanisms of nanostructure evolution in the candidate dealloying systems, summarized schematically in **Figure 8**. For Sc/V-Mn/Sc, autonomous mapping shows only a weak increase in characteristic length above about 600 °C, and the limited number of resolvable scattering peaks makes both its onset and its time dependence difficult to determine. Correlation of these processing coordinates with the structural, chemical-state, and elemental-distribution results indicates that oxygen entering from the exposed surface drives oxidation of Mn and Sc at high temperatures. Oxidation of Mn leads to decomposition of the V-Mn parent alloy, leaving V-rich nanoscale domains within a matrix of Mn-rich V-Mn and MnO.[33] The absence of Mn-Sc interdiffusion indicates that Sc does not act as a dealloying solvent in this system, and the observed nanostructure evolution is therefore attributed to oxidation-driven phase separation followed by growth or coarsening of the separated regions (**Figure 8a**). Although a metallic bicontinuous nanostructure does not form in this system, such oxidation-driven phase separation offers a route to nanostructured metal-metal oxide composites, an architecture used in dual-phase mixed ionic-electronic conducting (MIEC) membranes for gas separation and energy conversion.[34]

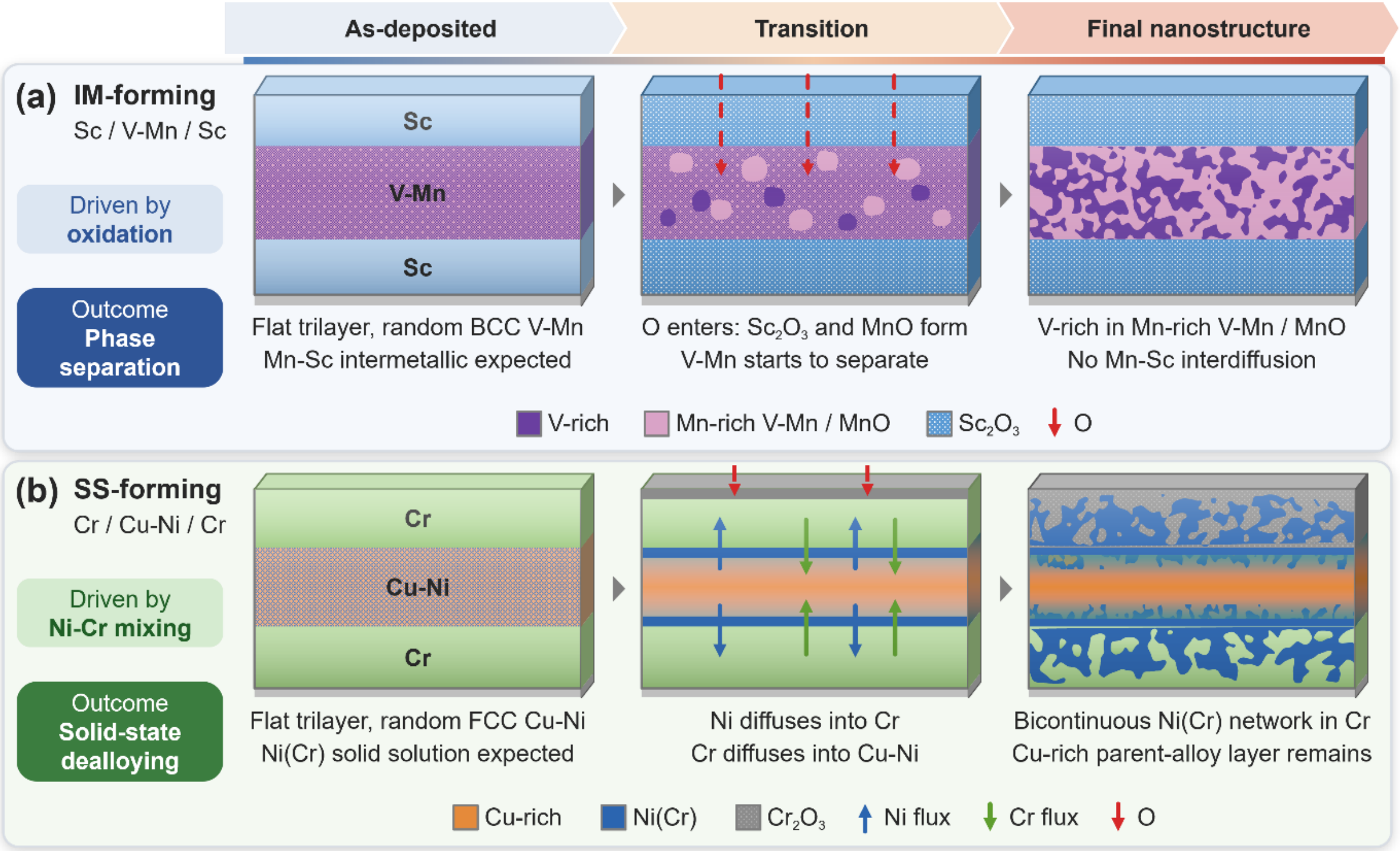

**Figure 8.** Schematic of the nanostructure evolution pathways in the two model systems. (a) Intermetallic (IM)-forming Sc/V-Mn/Sc. Surface oxidation drives phase separation of the V-Mn layer without Mn-Sc interdiffusion. (b) Solid-solution (SS)-forming Cr/Cu-Ni/Cr. Ni diffusion into the Cr solvent layers forms an interconnected Ni(Cr) network within the Cr layers and leaves a Cu-rich parent-alloy layer.

For Cr/Cu-Ni/Cr, autonomous exploration locates the morphological onset above 700 °C and the time-dependent growth observed after 2000 seconds, thereby defining the critical processing region for investigating the underlying pathway. The tri-signal exploration (**Section 3.7**) further shows that the change in the Cr chemical state is time-dependent and extends to lower temperatures with longer heating, whereas the structural and morphological transitions occur above temperature thresholds near 700 °C to 740 °C. The correlated measurements indicate that nanostructure formation proceeds through solid-state dealloying. Upon heating, the favorable interaction between Ni and Cr provides a thermodynamic driving force for Ni diffusion from the Cu-Ni parent-alloy layer into the adjacent Cr layers, while Cr simultaneously diffuses into the parent-alloy layer. This selective diffusion of Ni leaves a Cu-rich phase in the parent-alloy layer and forms an interconnected Ni(Cr) solid-solution network within the Cr layers, adjacent to the original interface (**Figure 8b**).

One possible pathway is that dealloying initially proceeds through interdiffusion across a planar interface, followed by the development of interfacial instabilities that give rise to interconnected Ni-rich ligaments extending into the Cr layers.[35] The Ni-depleted regions and finer features near the interfaces are also reminiscent of the compositional and morphological evolution predicted by phase-field simulations of liquid metal dealloying. Interestingly, the central parent-alloy layer appears to increase in thickness despite the selective dissolution of Ni, which may be associated with the concurrent diffusion of Cr into the parent alloy. Compared with liquid metal dealloying, the coupled diffusion and phase evolution on both sides of the solid–solid interface introduce additional complexity, raising questions regarding the relative elemental fluxes and their roles in interfacial instability and nanostructure formation during solid-state dealloying. Ni remains in a metallic state following diffusion into the Cr layers, while changes in its local coordination environment indicate that Cr is incorporated into the Ni-rich phase. Partial oxidation of Cr to $Cr_2O_3$ is likely associated with exposure of the Cr surface to oxygen and represents a competing process alongside Ni-Cr interdiffusion. Intermediate Cr states appear around 500 °C to 600 °C, before Cr oxide is observed (**Section 3.7**), consistent with Cr-Ni interdiffusion preceding surface oxidation. The continued increase in characteristic length after 2000 seconds may reflect continued coarsening of the connected Ni(Cr) zones.

These results connect back to the system design in **Section 3.1**, in which the two systems were selected so that the dissolved element would form an intermetallic with the solvent in Sc/V-Mn/Sc and a solid solution in Cr/Cu-Ni/Cr. Although both systems have a favorable B-C mixing enthalpy of similar magnitude, only the solid-solution system underwent solid-state dealloying. Because Cr is highly soluble in FCC Ni, whereas the solubility of Ni in BCC Cr is limited at these temperatures, Cr dissolves into Ni to form a Ni(Cr) solid solution, which drives Ni out of the Cu-Ni parent alloy. This selective removal of Ni leaves a Cu-rich parent-alloy layer and produces an interconnected Ni(Cr) network within the Cr layers. In contrast, the formation of an ordered Mn-Sc intermetallic may introduce additional kinetic constraints on interdiffusion compared with solid-solution formation. These constraints, together with Mn oxidation that occurred before any Mn-Sc interdiffusion within the explored time-temperature window, may explain why the intended Sc-mediated dealloying pathway was not accessed. A favorable mixing enthalpy alone is therefore insufficient to predict successful SSMD. The nature of the product phase, kinetic accessibility, and competition with oxidation must also be considered when selecting dealloying systems.

# 4. Conclusion

In this study, autonomous experimentation was used to explore thin-film solid-state metal dealloying (SSMD) across a two-dimensional time-temperature parameter space. Integration with multimodal X-ray characterization and real-time autonomous measurements enabled temperature- and time-dependent structural and morphological changes during dealloying and its associated processes to be identified across a thin-film materials library. The Sc/V-Mn/Sc and Cr/Cu-Ni/Cr architectures were selected as model systems to compare intermetallic-forming and solid-solution interactions, respectively, between the dissolved and solvent metals. The temperature gradient along each stripe provided a snapshot of the temperature-dependent transitions, and the autonomous exploration, starting from the pristine reference, followed the evolution of these transitions across the joint time-temperature space. The in-situ autonomous experiments then resolved the onset and evolution of the corresponding nanostructural changes.

The two systems revealed two distinctly different pathways for nanostructure formation: oxidation-driven phase separation and interdiffusion-driven solid-state dealloying.. In Sc/V-Mn/Sc, the absence of Mn-Sc interdiffusion shows that Sc does not mediate the dealloying process. Instead, Mn is partly oxidized, leaving V-rich nanoscale domains with a characteristic spacing on the order of 10 nm within a matrix of Mn-rich V-Mn and MnO. In Cr/Cu-Ni/Cr, Ni diffuses from the Cu-Ni parent-alloy layer into the Cr solvent layers, while Cr diffuses into the parent alloy. Changes in the local chemical environment further support the incorporation of Cr into the metallic Ni-rich phase and the formation of an interconnected Ni(Cr) nanostructure within the Cr layers,. Cross-sectional SEM and STEM-EDS measurements validate the nanostructure formation and elemental diffusion identified by the autonomous X-ray characterization platform. The formation of an interconnected nanostructure across an initially planar solid-solid interface highlights the potential role of interfacial instabilities in solid-state dealloying. These observations provide a basis for future mechanistic investigations into the interplay between elemental diffusion, phase evolution, and morphological instability at reactive solid–solid interfaces. The contrasting transformation pathways provide insights into materials selection for SSMD, highlighting the importance of considering not only favorable mixing enthalpy but also the nature of the product phases, kinetic accessibility, and competition with oxidation.

Temperature strongly influences the initial transformations in both thin-film systems. In Cr/Cu-Ni/Cr, the pronounced morphological transition occurs above approximately 700 °C, followed by continued time-dependent nanostructure coarsening after approximately 2000 seconds. The autonomous workflow efficiently identifies critical processing conditions within the materials library and connects morphological, structural, chemical-state, and elemental information, enabling the identification of distinct transformation pathways and the development of mechanistic hypotheses for nanostructure formation. The experimental data acquired in this way can be used to construct machine-learning datasets, refine future models, and support the design and discovery of dealloyed materials. Beyond dealloying, this approach is applicable to other irreversible materials transformations involving coupled phase changes, morphological evolution, and chemical reactions, where the specimen continuously evolves during processing and previously sampled states cannot be revisited. Finally, the integration of three techniques, GISAXS, GIWAXS, and XANES, into joint autonomous decision-making across two beamlines demonstrated the feasibility of cross-beamline multimodal autonomous experimentation. This approach further enabled the comparison of time-dependent chemical-state changes with temperature-dependent structural and morphological transitions within a common processing parameter space.

## Conflicts of interest

The authors declare no conflict of interest.

## Acknowledgements

This work was supported by the National Science Foundation under Grant No. DMR-1752839. The authors acknowledge the support provided via the Faculty Early Career Development Program (CAREER) and the Metals and Metallic Nanostructures Program of the National Science Foundation. This research used resources, Beamline for Materials Measurement (BMM, 6-BM) and Complex Materials Scattering Beamline (CMS, 11-BM) of the National Synchrotron Light Source II (NSLS-II), a U.S. Department of Energy (DOE) Office of Science User Facility operated for the DOE Office of Science by Brookhaven National Laboratory (BNL) under Contract No. DE-SC0012704. This research used Electron Microscopy, Nanofabrication, and Materials Synthesis and Characterization Facilities of the Center for Functional Nanomaterials (CFN), which is a U.S. DOE Office of Science Facility, at Brookhaven National Laboratory under Contract No. DE-SC0012704. The authors thank Dr. Pawel W. Majewski (University of Warsaw) for the design and fabrication of the photothermal annealer (PTA). Cheng-Chu Chung acknowledges the support of a student fellowship from the Joint Photon Sciences Institute (JPSI).

## Author contributions

C.-C.C., Y.-c.K.C.-W., and K.G.Y. conceptualized the research. C.-C.C. wrote the user proposals for beamtime at the CMS and BMM beamlines of NSLS-II, BNL, and for instrument time at CFN, with input from R.L., K.G.Y., and Y.-c.K.C.-W. C.-C.C. performed the DC sputter deposition and PTA thermal treatments. K.G.Y. provided training and supervision for the PTA system. C.-C.C. conducted the synchrotron experiments at the CMS and BMM beamlines. R.L., S.W., H.Z., K.G.Y., and M.M.N. provided scientific insight, technical support, and guidance on data analysis for the CMS experiments. P.M.M. and B.R. provided scientific insight and technical support for the BMM experiments, enabling multimodal characterization coordinated with the CMS measurements. N.T. and M.L. trained C.-C.C. in sputter deposition. F.C. trained C.-C.C. in cross-sectional imaging and TEM sample preparation using FIB-SEM at CFN. K.K., S.Z., and C.Z. assisted with the STEM-EDS characterization. C.-C.C. and Y.-c.K.C.-W. drafted the manuscript, incorporating contributions from all co-authors.

**Supporting Information**

# Autonomous Exploration of the Time-Temperature Parameter Space for Thin-Film Solid-State Metal Dealloying

Cheng-Chu Chung[1*], Ruipeng Li[2], Siyu Wu[2], Honghu Zhang[2], Phillip M. Maffettone[2], Marcus M. Noack[3], Carly Zincone[1], Kim Kisslinger[4], Sheng Zhang[5], Fernando Camino[4], Ming Lu[4], Nikhil Tiwale[4], Bruce Ravel[6], Kevin G. Yager[4], Yu-chen Karen Chen-Wiegart[1, 2]

1 Department of Materials Science and Chemical Engineering, Stony Brook University, Stony Brook, NY 11794, USA
2 National Synchrotron Light Source II, Brookhaven National Laboratory, Upton, NY 11973, USA
3 Applied Mathematics and Computational Research Division, Lawrence Berkeley National Laboratory, Berkeley, CA, 94720, USA
4 Center for Functional Nanomaterials, Brookhaven National Laboratory, Upton, NY 11973, USA
5 Advanced Science Research Center, The Graduate Center of the City University of New York, New York, NY 10031, USA
6 Material Measurement Laboratory, National Institute of Standards and Technology, Gaithersburg, MD 20899, USA

## S1. Gaussian-process model and kernel

The composite kernel used in this work is the product of a stationary Matérn kernel and a periodic kernel acting on the time coordinate. Anisotropic correlations were learned through independent correlation length scales for position and time, allowing the model to account for different rates of variation along the two axes. For two points $z = (t, x)$ and $z' = (t', x')$ of the parameter space, the kernel was evaluated as

$$k(z, z') = \sigma^2 k_M(r) k_P(\Delta t) \tag{1}$$

where $\sigma^2$ is the signal variance, $r$ is the anisotropically scaled separation between the two points, and $\Delta t = |t - t'|$ is their separation in time. The separation combines the two input dimensions as

$$r = \left[ \left( \frac{x - x'}{\ell_x} \right)^2 + \left( \frac{t - t'}{\ell_t} \right)^2 \right]^{1/2} \tag{2}$$

with $\ell_x$ and $\ell_t$ the correlation length scales along the position and time axes, respectively. The Matérn component of Eq. (1) follows the general form

$$k_M(r) = \frac{2^{1-\nu}}{\Gamma(\nu)} \left( \sqrt{2\nu} r \right)^{\nu} K_{\nu} \left( \sqrt{2\nu} r \right) \tag{3}$$

in which $\Gamma$ is the gamma function, $K_\nu$ is the modified Bessel function of the second kind, and $\nu$ is the smoothness parameter, which controls the differentiability of the modeled response. For the half-integer value $\nu = 3/2$ used here, Eq. (3) reduces to the closed form

$$k_M(r) = \left(1 + \sqrt{3}r\right)\exp\left(-\sqrt{3}r\right) \tag{4}$$

which is the expression evaluated during the experiment. The more common squared-exponential kernel, $\exp(-r^2/2)$, obtained as $\nu \rightarrow \infty$, assumes an infinitely differentiable response, a smoothness condition that is generally unrealistic for physical processes, whereas the Matérn form at this value is only once differentiable and therefore does not oversmooth the transition onsets of interest here.[36] The periodic component of Eq. (1), an exponential sine-squared kernel, acts on the time separation alone and is given by

$$k_P(\Delta t) = \exp\left[\frac{-2\sin^2\left(\frac{\pi \Delta t}{p}\right)}{\ell_p^2}\right] \tag{5}$$

where $p$ is the period and $\ell_p$ the associated length scale. The period and length scale of the periodic component were treated as free hyperparameters rather than fixed to any physical cycle. Because the period is fitted to the measurements, the data determines how much weight the component carries. When the fitted period is long relative to the duration of the exploration, the periodic factor varies negligibly over the sampled time separations and the covariance is dominated by the Matérn term. The component therefore provided additional flexibility along the time axis without imposing periodic behavior on the dealloying response. The kernel therefore carries five hyperparameters: the signal variance $\sigma^2$, the position and time correlation length scales $\ell_x$ and $\ell_t$, and the length scale $\ell_p$ and period $p$ of the periodic component.

## S2. Post-hoc reanalysis and uncertainty calibration

As summarized in **Section 2.5**, the real-time response was extracted by automated fitting within a fixed $q$ window and was therefore sensitive to features that shifted out of the window, disappeared, or were replaced by a new peak during dealloying, as well as to transient detector artifacts. For example, in the Sc/V-Mn/Sc system the broad V-Mn peak tracked at the start of the exploration vanished at high temperature and was replaced by the V (110) peak. The maps reported in **Figures Error! Reference source not found.** and **4** were therefore obtained by post-hoc reanalysis of the full two-dimensional patterns recorded at the autonomously selected $(t, x)$ conditions. The two-dimensional GIWAXS patterns were first denoised to remove isolated outlier pixels using scikit-image. Hot pixels above a fixed intensity threshold were masked, each image was compared with a median-filtered copy, pixels whose residual exceeded a threshold set as a fraction of the standard deviation of the residual image were flagged as outliers, and the flagged pixels were filled by biharmonic inpainting from the surrounding pixels. The relevant features were then re-extracted as described in **Section 2.5**, with the GISAXS peak position determined by model-free peak finding in place of the real-time Guinier analysis and the GIWAXS peaks refit by Gaussian peak functions in SciAnalysis within the fitting windows defined there, and the GP model was retrained on the refit values to give the posterior mean maps. In this reanalysis, each fitted value was weighted by its estimated uncertainty. Because the error bars from peak fitting reflect only counting statistics within a single pattern, and not additional variation arising from the domains or crystallites illuminated at each position, small deviations in sample position and temperature, or imperfections of the peak-shape model, they can underestimate the actual measurement uncertainty. For each sample, the error bars were therefore assessed by leave-one-out cross-validation, in which each measurement was predicted by the GP trained on the remaining measurements. Each prediction error was standardized by the combined posterior and measurement uncertainty, with the hyperparameters held fixed, and a robust estimate of the spread of these standardized residuals, which is expected to be close to unity for well-estimated uncertainties, was used as a guide to the appropriate uncertainty level. All error variances were then scaled by a common factor chosen so that the GP model neither followed point-to-point scatter nor smoothed out features supported by several neighboring measurements. Where the cross-validation estimate was unstable, for example because of a few poorly fitted patterns, this factor was selected by inspecting the residuals and the resulting maps. This correction preserves the relative weighting between measurements while preventing point-to-point scatter from appearing as spurious structure in the maps, particularly in the first-derivative maps. Because it was not applied during the real-time exploration, it is one reason the post-hoc maps differ from the real-time model. First-derivative maps, $\partial z/\partial t$ and $\partial z/\partial T$, where z is the mapped quantity, were computed from the posterior mean evaluated on a regular time-temperature grid by central finite differences, and are reported in units of z per second and per °C, respectively. Symmetric color limits were set at the 98th percentile of the absolute derivative. Because the acquisition function is the posterior variance, which depends mainly on where measurements have been made and only indirectly, through the learned hyperparameters, on the measured values, the conditions selected during the experiment remain a valid sampling of the $(t, x)$ space for this reanalysis.

## S3. Hierarchy of autonomous decision modes

A hierarchy of autonomous decision modes was implemented on a common design space of sample position, and hence temperature, and heating time, all based on Gaussian-process (GP) surrogates in gpCAM. In the single-signal mode, used for Sc/V-Mn/Sc, a GP of one signal, either the GISAXS radius of gyration or the GIWAXS main-peak position, drove the measurement sequence, and each next point was selected by the posterior-variance acquisition function described in **Section 2.4** and **Section S2**, under motor-speed and time-causality constraints. In the dual-signal mode, used for Cr/Cu-Ni/Cr, GIWAXS and GISAXS acquired simultaneously at CMS were modeled jointly by a multi-task GP that learns the covariance between the two signals, and points were selected with the same acquisition function applied to the joint model. In the tri-signal mode, Cr K-edge XANES from BMM was added as a third task and incorporated asynchronously as spectra became available, extending decision-making across beamlines. In all modes, the CMS loop also coordinated the sample twin at BMM by dispatching the most recently selected position for XANES at the corresponding absorption edge at preset heating times (300 seconds to 5400 seconds, with the tri-signal maps fitted over 0 seconds to 6000 seconds), so that chemical, structural, and morphological information was collected on a shared time base. To keep pace with the CMS exploration, the XANES acquisition was shortened by limiting the integration time, energy interval, and energy range. After the experiment, each modality was modeled by its own GP over the common time-temperature domain, and the resulting maps were compared on a shared grid to locate the transition of each change.

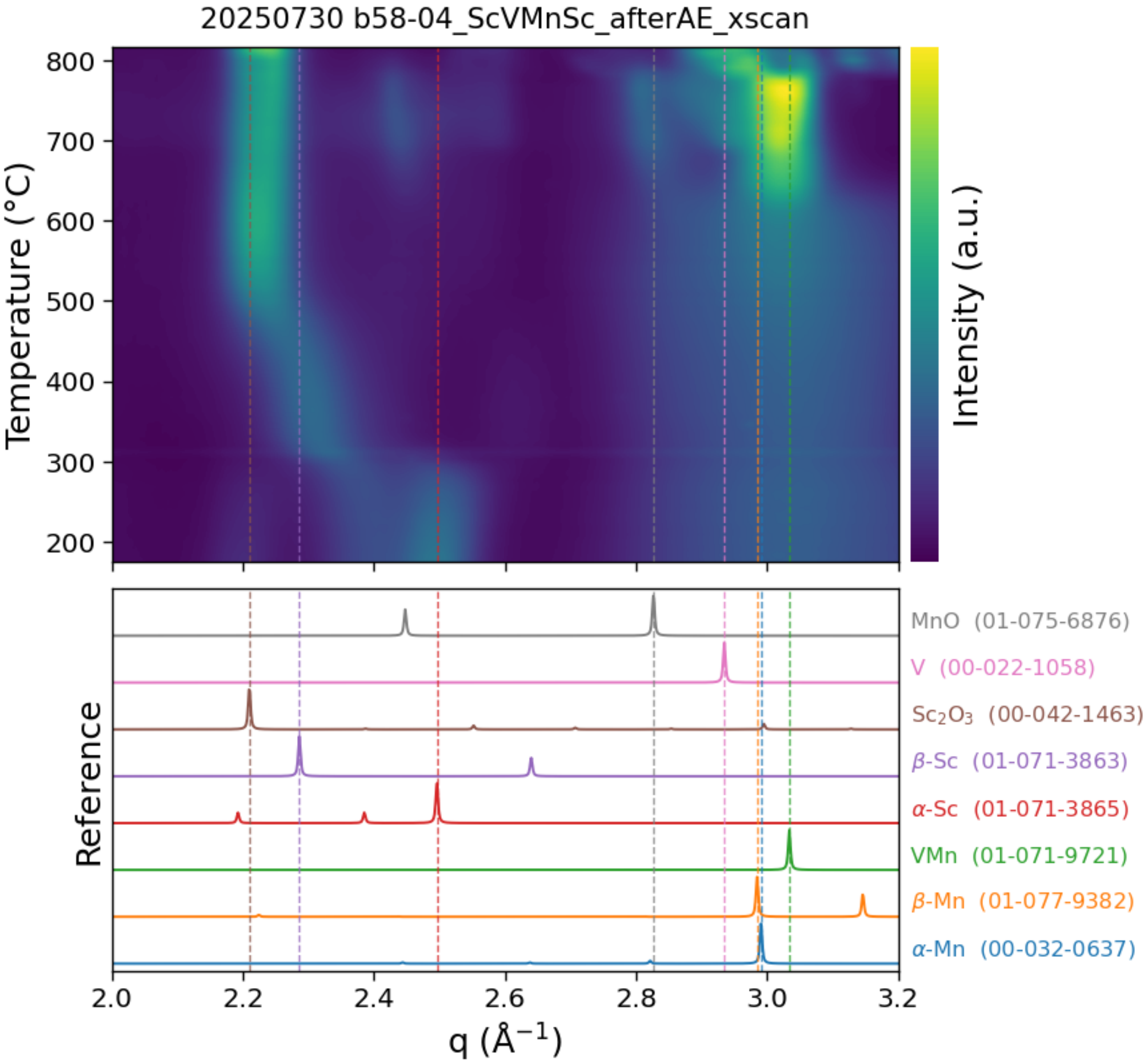

**Figure S1.** Zoomed-in view of the in-situ GIWAXS data of the Sc/V-Mn/Sc thin film shown in **Figure 2e**, shown as an intensity map versus temperature and $q$ (top), with phase identification against reference patterns of the candidate phases (bottom). ICDD PDF card numbers are given in parentheses, and dashed lines mark the reference peak positions of the metallic, intermetallic, and oxide phases considered.

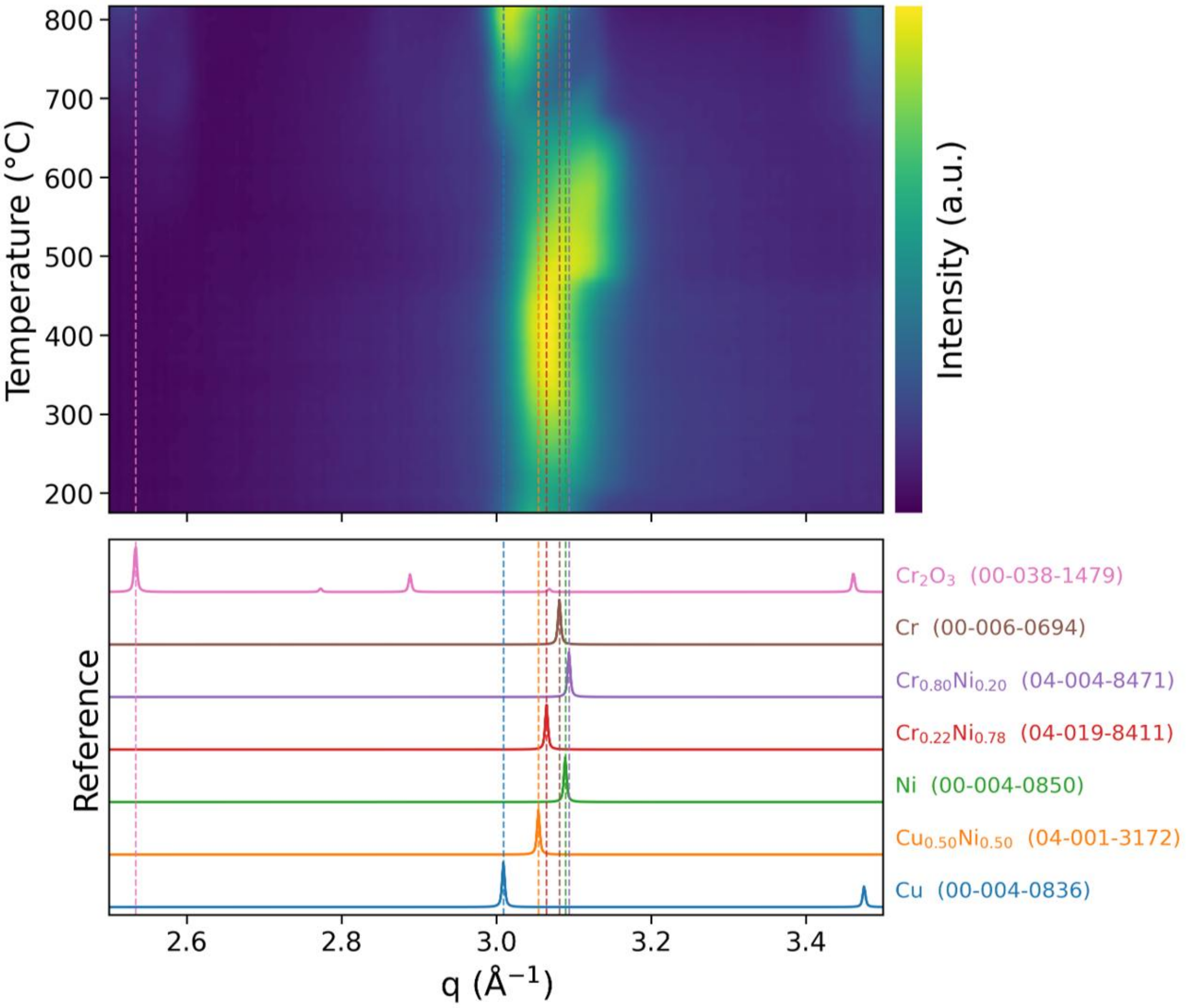

**Figure S2.** Zoomed-in view of the in-situ GIWAXS data of the Cr/Cu-Ni/Cr thin film shown in **Figure 2f**, shown as an intensity map versus temperature and $q$ (top), with phase identification against reference patterns of the candidate phases (bottom). ICDD PDF card numbers are given in parentheses, and dashed lines mark the reference peak positions of the metallic, solid-solution, and oxide phases considered.

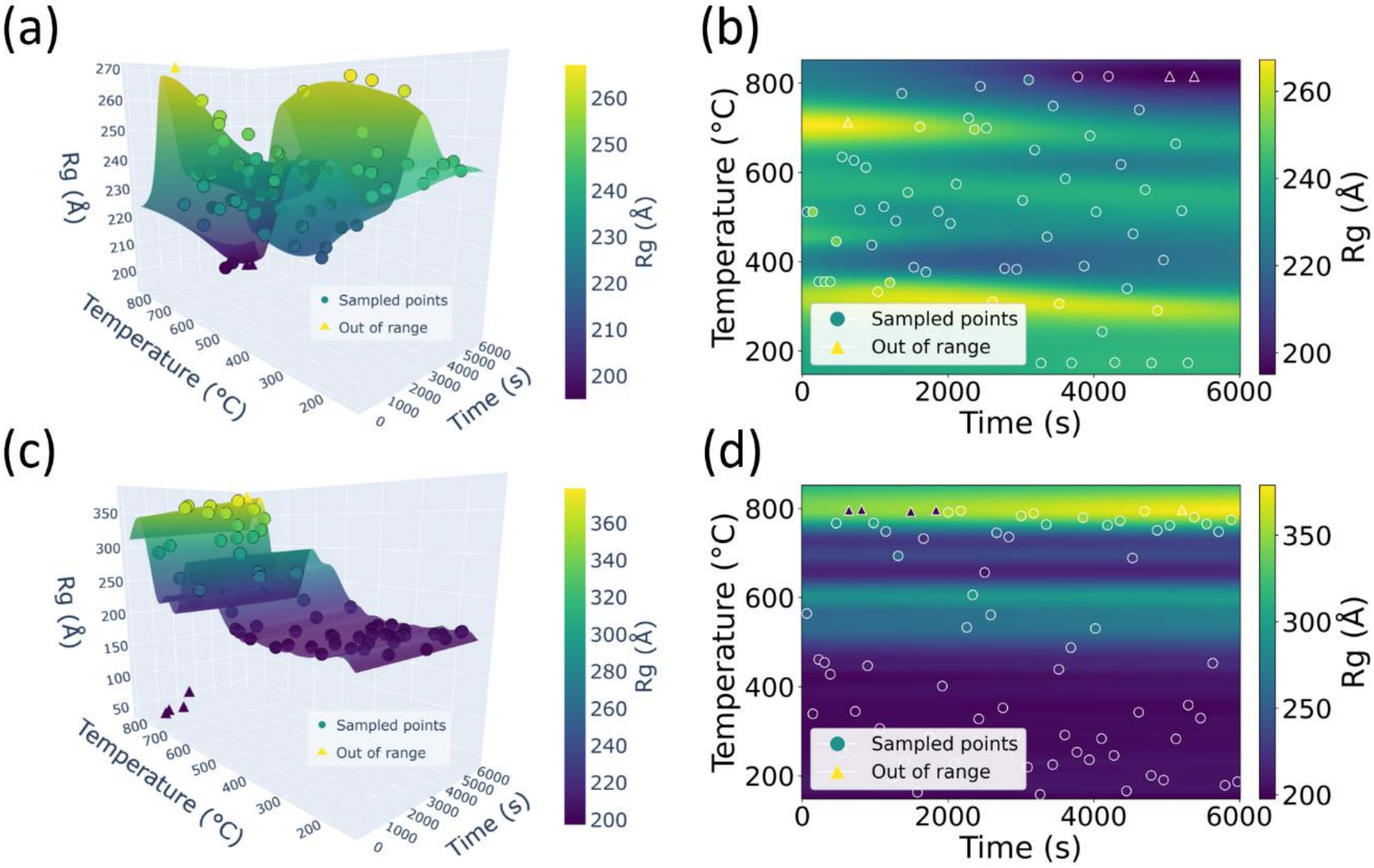

**Figure S3.** Real-time GP model of the radius of gyration ($R_g$) obtained by Guinier analysis of the GISAXS linecuts during the GISAXS-driven autonomous experiments, shown as (a, c) 3D surfaces and (b, d) 2D maps for (a, b) Sc/V-Mn/Sc and (c, d) Cr/Cu-Ni/Cr. Circles mark the autonomously sampled conditions, and triangles mark measurements whose fitted values fall outside the color-bar range of the GP-predicted surface.

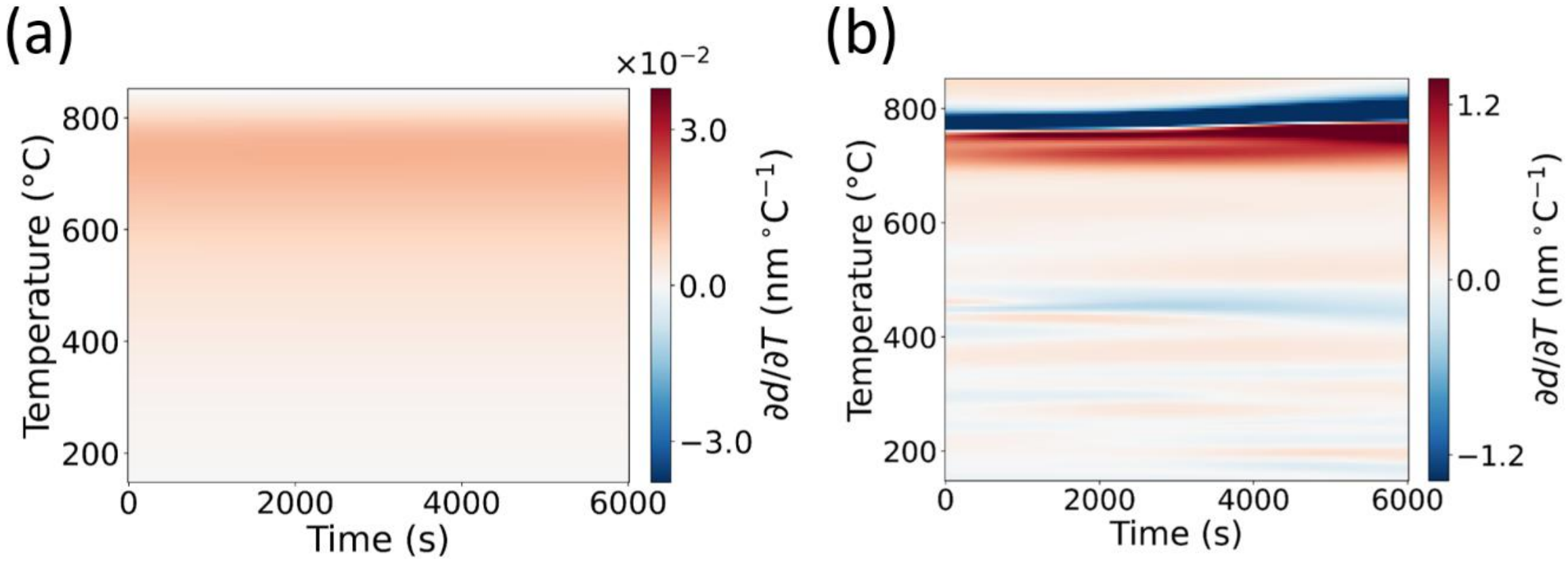

**Figure S4.** Temperature derivative, $\partial d/\partial T$, of the post-hoc characteristic length maps for (a) Sc/V-Mn/Sc and (b) Cr/Cu-Ni/Cr, complementing the time derivative shown in **Figure 3d**.

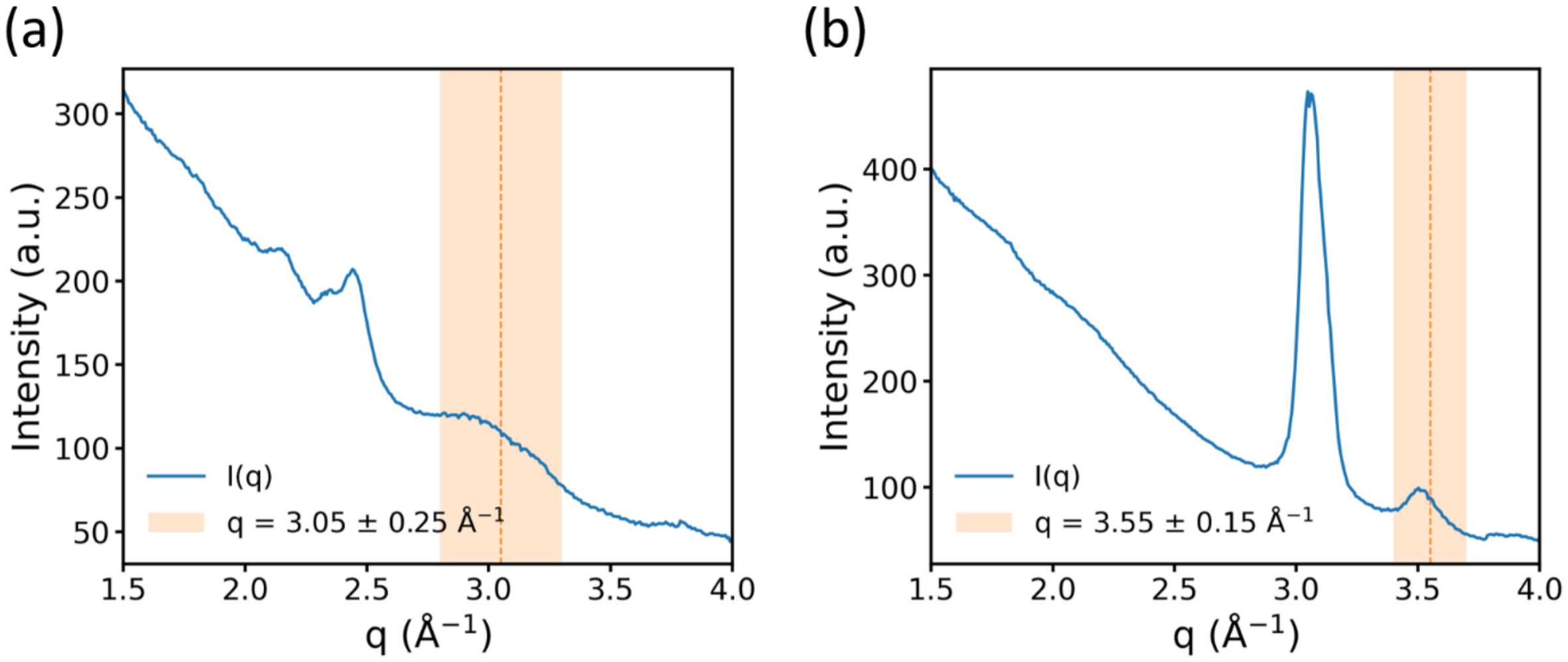

**Figure S5**. GIWAXS of the as-deposited (a) Sc/V-Mn/Sc and (b) Cr/Cu-Ni/Cr thin films, used to define the initial target peaks for the GIWAXS-driven autonomous experiments.

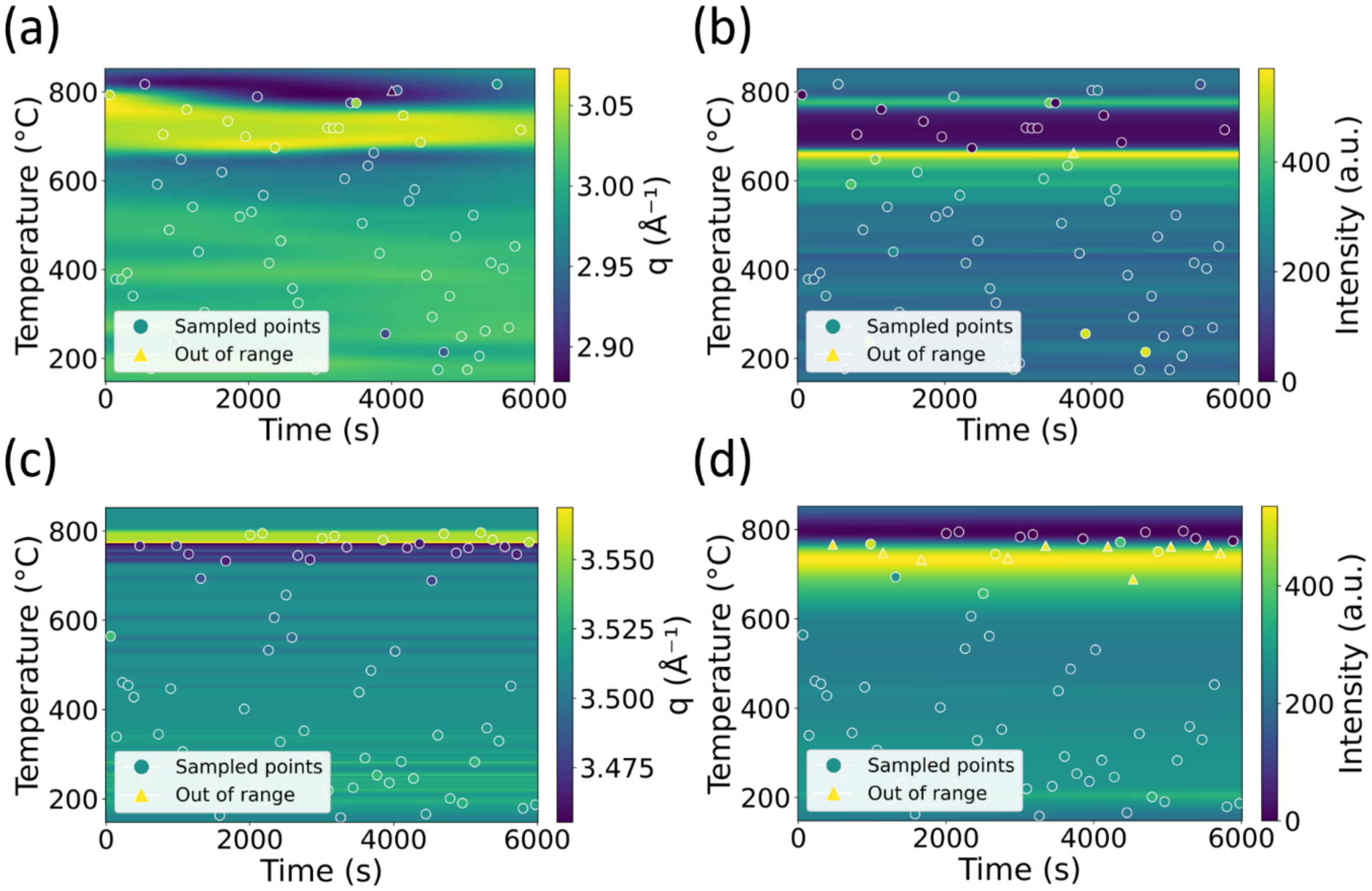

**Figure S6.** Real-time GP models from the GIWAXS-driven autonomous experiments, based on Gaussian fitting of the target peak: (a) peak position and (b) peak intensity of the V-Mn peak for Sc/V-Mn/Sc, and (c) peak position and (d) peak intensity of the Ni (200) peak for Cr/Cu-Ni/Cr. Circles mark the autonomously sampled conditions, and triangles mark measurements whose fitted values fall outside the color-bar range of the GP-predicted surface.

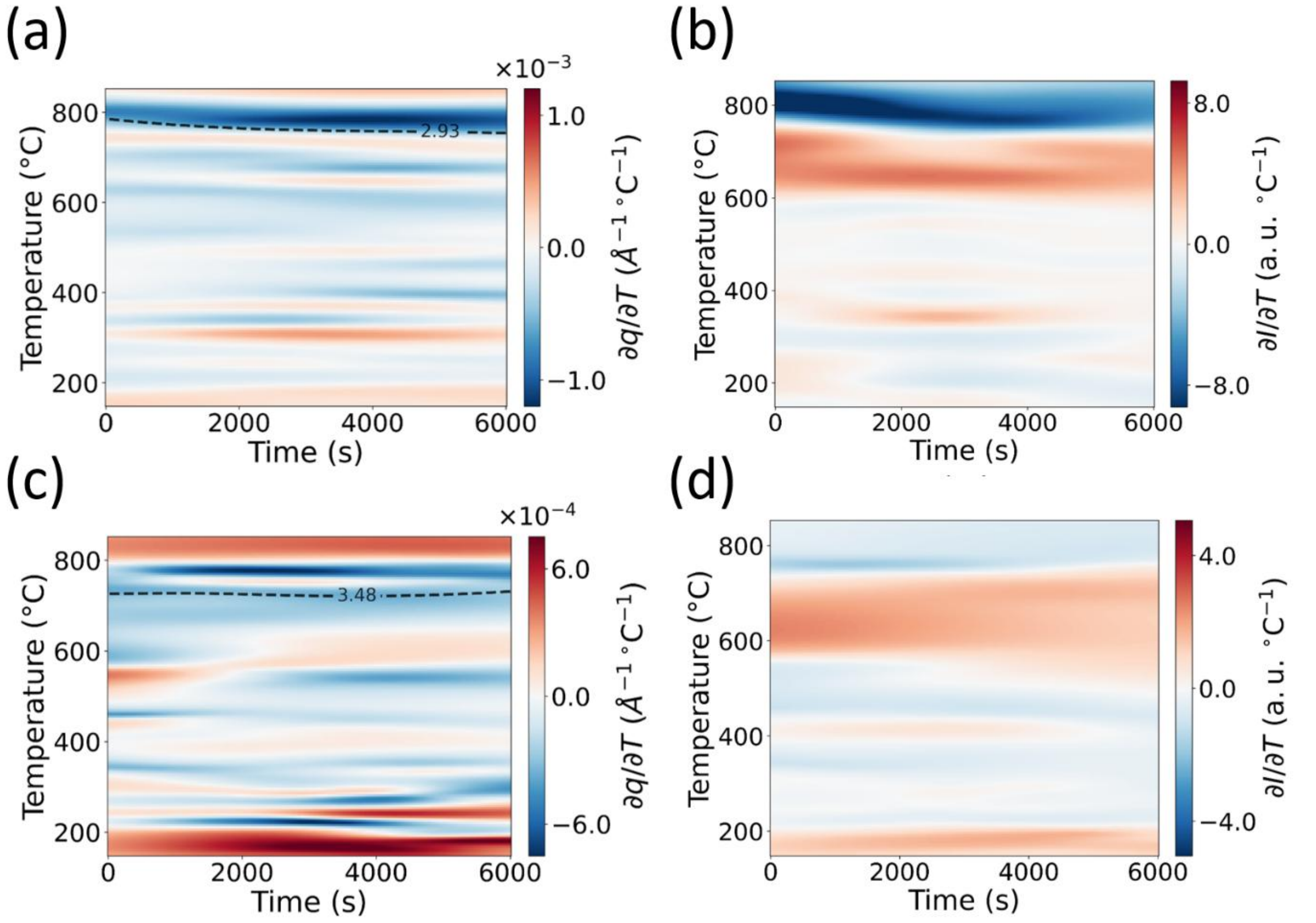

**Figure S7**. Temperature derivatives of the post-hoc GIWAXS maps: (a) $\partial q/\partial T$ and (b) $\partial I/\partial T$ for Sc/V-Mn/Sc, and (c) $\partial q/\partial T$ and (d) $\partial I/\partial T$ for Cr/Cu-Ni/Cr. Dashed lines mark the contours at $q = 2.93$ $Å^{-1}$ for V (110) in (a) and $q = 3.48$ $Å^{-1}$ for Cu (200) in (c). These maps complement the time derivatives in **Figure 4**.

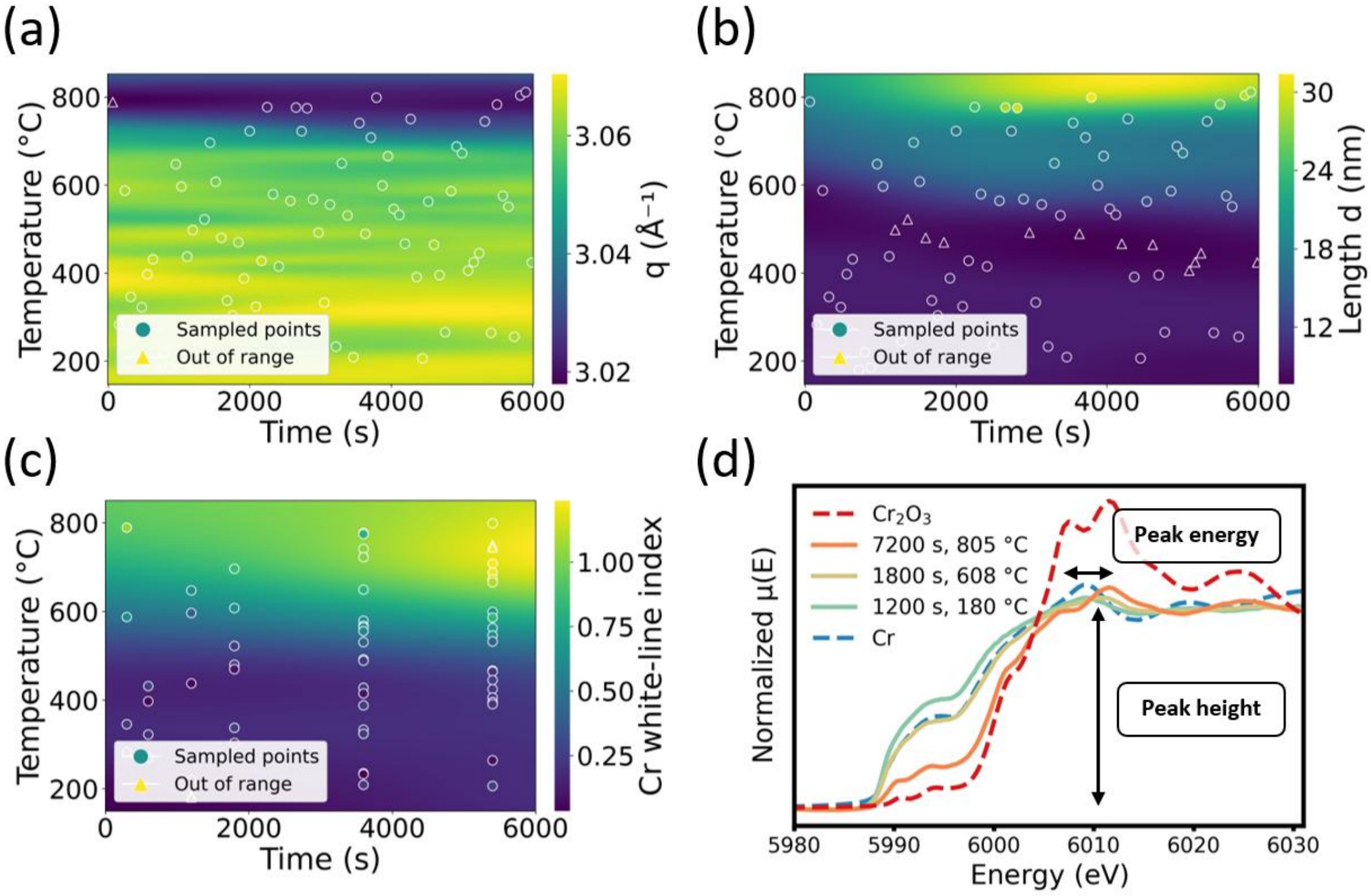

**Figure S8.** Individual GP maps and XANES feature extraction for the tri-signal autonomous exploration of the Cr/Cu-Ni/Cr thin film. GP maps of (a) the GIWAXS peak position fitted within $q = 3.05 \pm 0.25$ $Å^{-1}$, (b) the GISAXS characteristic length $d$, and (c) the Cr white-line index over the 150 °C to 850 °C and 0 seconds to 6000 seconds domain. Circles mark the sampled conditions, and triangles mark measurements whose fitted values fall outside the color-bar range of the GP-predicted surface. The XANES conditions in (c) follow the preset heating times dispatched to BMM. (d) Representative normalized Cr K-edge XANES spectra. The white-line peak energy and normalized peak height, indicated by the arrows, were extracted from each spectrum and min-max scaled to construct the white-line index.